\pdfoutput=1
\documentclass[11pt,letterpaper]{article}

\usepackage[T1]{fontenc}
\usepackage[utf8]{inputenc}
\usepackage{lmodern}
\usepackage[margin=1in]{geometry}
\usepackage{microtype}
\usepackage{amsmath,amssymb,amsthm,mathtools}
\usepackage{authblk}
\usepackage[round,authoryear]{natbib}
\usepackage{booktabs}
\usepackage{array}
\usepackage{xcolor}
\usepackage{graphicx}
\usepackage[font=normalsize,labelfont=md,labelsep=period]{caption}
\usepackage[colorlinks=true,citecolor=blue,linkcolor=blue,urlcolor=blue,
  bookmarksnumbered=true,
  pdftitle={Risk and ambiguity in linear credibility},
  pdfsubject={Actuarial science, credibility theory, distributionally robust optimization}]{hyperref}

\newcommand{\E}{\mathbb{E}}

\newcommand{\R}{\mathbb{R}}
\newcommand{\ones}{\boldsymbol{1}}
\newcommand{\dd}{\mathrm{d}}
\newcommand{\cQ}{\mathcal{Q}}
\newcommand{\cW}{\mathsf{W}}
\newcommand{\Var}{\operatorname{Var}}
\newcommand{\Cov}{\operatorname{Cov}}
\newcommand{\Corr}{\operatorname{Corr}}

\theoremstyle{plain}
\newtheorem{theorem}{Theorem}
\newtheorem{proposition}{Proposition}

\newtheorem{corollary}{Corollary}
\theoremstyle{definition}

\theoremstyle{remark}
\newtheorem{remark}{Remark}

\title{Risk and ambiguity in linear credibility}

\author{Christopher Blier-Wong}
\affil{Department of Statistical Sciences, University of Toronto}

\date{December 30, 2026}

\begin{document}
\maketitle

\begin{abstract}
In classical credibility theory, one estimates the next period's risk premium for a policyholder as a combination of the collective premium and the policyholder's historical claims. In the Bühlmann--Straub model, the assumption is that the underlying probability model is known and stable over time. In practice, however, insurers also face model ambiguity when the collective premium is misspecified or the claim distributions shift over time. In this paper, we develop a distributionally robust credibility framework in the Bühlmann--Straub model and examine how this ambiguity alters the credibility weights. We show that ambiguity about the collective premium increases credibility, ambiguity about individual claims lowers it, and dependence uncertainty between their errors pushes credibility toward zero or one. Under Wasserstein ambiguity, the exposure of large years can be capped, and with data drift, older periods receive less credibility weight. Under $f$-divergence ambiguity, classical exposure proportions remain optimal for exponential dispersion families, and the credibility weights also depend on higher moments.
\end{abstract}


\section{Introduction}\label{sec:intro}

Linear credibility is a tool to determine how an insurer should combine the collective premium with a policyholder's historical experience to estimate future risk. Under the model of \citet{buhlmann1967} and \citet{buhlmann1970}, experience rating combines two imperfect predictors of a policyholder's risk premium: the collective premium $\mu_0$ and the policyholder's historical claim average \citep{buhlmann2005,klugman2019}. The weight assigned to each predictor depends on two variance components that measure \emph{risk}. The expected process variance $\sigma^2$ measures within-risk variability in individual claims, and the variance of the hypothetical means $\tau^2$ measures heterogeneity around $\mu_0$. Among all linear estimators, \citet{buhlmann1970} derive the credibility estimator that minimizes expected squared error. Because that error depends only on the first and second moments, their estimator is also minimax across every model sharing those moments. Given historical claim ratios $X_1, \dots, X_T$ with period exposures $v_1, \dots, v_T$ and total exposure $v_\bullet = v_1 + \dots + v_T$, their credibility estimator of the policyholder's future risk premium is
\begin{equation}\label{eq:intro-bs}
\widehat{\mu}^{\mathrm{BS}} = \left(1 - Z^{\mathrm{BS}}\right)\mu_0 + Z^{\mathrm{BS}} \sum_{t=1}^T p_t^* X_t, \qquad p_t^* = \frac{v_t}{v_\bullet}, \qquad Z^{\mathrm{BS}} = \frac{v_\bullet}{v_\bullet + \sigma^2 / \tau^2},
\end{equation}
where $Z^{\mathrm{BS}}$ is the credibility weight placed on individual experience and $p_1^*, \dots, p_T^*$ are the period weights that determine how much each historical claim ratio $X_t$ contributes to the individual claim average.

This classical result relies on assumptions that are often violated in practice. Insurance companies also face \emph{ambiguity}: uncertainty about whether the probability model generating the two predictors is correctly specified or stable over time. The collective premium can lag behind the current loss costs, and historical claims may fail to reflect the most recent loss conditions because of reporting changes, anomalous calendar years, social inflation, or climate change. While some shifts, such as economic inflation, can be adjusted directly in historical claim data, effects such as social inflation \citep{oh2025} or evolving climate risk \citep{ipcc2022} are difficult to quantify or forecast accurately. We can therefore group that remaining uncertainty into model ambiguity. Reporting practices, bonus hunger, or policy limits can also create dependence between individual claim errors and the underlying risk, linking the errors of both predictors.

Under model ambiguity, past observations no longer have the same value for estimating future risk premiums. We are therefore interested in how ambiguity alters the credibility weight and the period weights. To do so, we develop a distributionally robust theory of linear credibility in the Bühlmann--Straub model using distributionally robust optimization \citep{kuhn2025}. Classical credibility appears early in this literature, using moment ambiguity sets \citep{scarf1958}. We expand this model by considering more general ambiguity sets that allow for uncertainty about the moments $(\mu_0, \sigma^2, \tau^2)$, predictor dependence, and full distributions centred around a baseline model. We show that different sources of model uncertainty push credibility in opposite directions and alter how historical exposure should be weighted. This perspective also unifies approaches to robust credibility, including uncertain priors \citep{eichenauer1988,hong2022} and evolutionary credibility \citep{gerber1975,sundt1981}.

\begin{figure}[ht]
\centering
\includegraphics{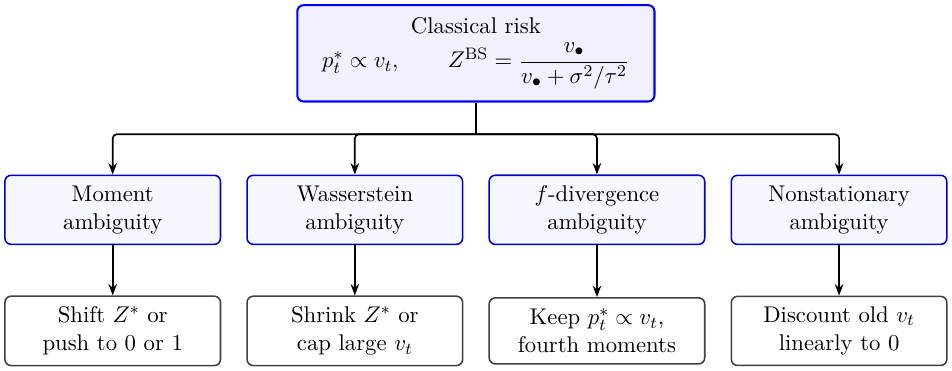}
\caption{Conceptual progression from classical credibility to distributionally robust credibility under four sources of model ambiguity in the Bühlmann--Straub model.}
\label{fig:conceptual-map}
\end{figure}

Our analysis addresses two practical questions for experience rating: how much credibility individual experience should receive relative to the collective premium, and how much relevant information historical exposure retains as volume grows or time passes. In Figure~\ref{fig:conceptual-map}, we outline how four distinct sources of ambiguity modify the classical Bühlmann--Straub credibility weight $Z^{\mathrm{BS}}$ and period weights $p_t^*$ \citep{buhlmann1970}, replacing $Z^{\mathrm{BS}}$ with a minimax credibility weight $Z^*$ that minimizes the worst-case expected squared error. In Proposition~\ref{prop:moment-box}, we show that when $\mu_0$, $\sigma^2$, and $\tau^2$ lie in specified intervals, we can separate the minimax weight $Z^*$ into a risk component and an ambiguity component, so ambiguity raises or lowers credibility depending on which predictor is less reliable. In Proposition~\ref{prop:dependence-pol}, we show that under dependence uncertainty between the two predictors, diversification of prediction error breaks down and $Z^*$ shifts toward zero or one. Under Wasserstein and nonstationary ambiguity, classical exposure weights need no longer be optimal: we show in Theorem~\ref{thm:w2-unweighted} that large exposure years can be capped, and in Theorem~\ref{thm:evolving} that older exposures are discounted linearly to zero. Under $f$-divergence ambiguity, we prove in Theorem~\ref{thm:edf-invariance} that classical exposure weights remain optimal for standard actuarial families, while we show in Theorem~\ref{thm:chi2-weights} and Corollary~\ref{cor:chi2-kurtosis} that, in additive models, fourth moments determine the credibility adjustment even under squared error loss.

The remainder of the paper is organized as follows. In Section~\ref{sec:moment}, we formulate the robust credibility problem as two imperfect predictors of future risk. We then study moment ambiguity, decomposing risk and ambiguity within the credibility weights when $(\mu_0, \sigma^2, \tau^2)$ vary within intervals. In Section~\ref{sec:wasserstein}, we study Wasserstein ambiguity and show that it caps exposures for large periods. In Section~\ref{sec:divergence}, we study $f$-divergence ambiguity, prove that classical exposure weights remain optimal for exponential dispersion families, and show how the optimal credibility weights under $\chi^2$ ambiguity depend on excess kurtosis. In Section~\ref{sec:evolving}, we study nonstationary ambiguity and show that the optimal credible weights discount older years linearly. We present numerical illustrations in Section~\ref{sec:numerics} and conclude in Section~\ref{sec:conclusion}.

\subsection{Related literature}\label{subsec:literature}

The linear credibility model was introduced by \citet{buhlmann1967, buhlmann1970}. A comprehensive treatment appears in \citet{buhlmann2005}, and \citet{heilmann1989} derives credibility formulas for several premium principles from weighted squared error losses. Subsequent work on robust credibility has addressed three main extensions. First, researchers examined uncertainty about the prior distribution of the risk parameter through gamma-minimax theory \citep{eichenauer1988,gomezdeniz2009} and imprecise probability \citep{hong2022}. Second, \citet{kunsch1992}, \citet{gisler1993}, and \citet{garrido2000} protected experience rating against extreme individual claims by replacing squared error with bounded influence functions and truncated claim ratios. Third, evolutionary credibility models capture changing risk parameters over time \citep{gerber1975,sundt1981,ledolter1991,mahler1998}, typically by specifying parametric state-space or autoregressive dynamics.

Recent research has extended credibility theory in three directions. First, dynamic and evolutionary models have been studied to establish when state-space random effects preserve natural recency ordering of credibility weights \citep{ahn2021} and to make Bayesian updating tractable for collective risk models \citep{ahn2023}. Second, several contributions generalize quadratic credibility to capture full distributional features, prior specification, and scalability across large portfolios through reference Bayesian credibility \citep{gomezdeniz2022}, surrogate experience rating \citep{calcetero2024}, and generalized Laplace approximations that retain claim skewness \citep{oh2026}. Third, multivariate credibility models extend experience rating to dependent multi-peril portfolios and joint distribution functions \citep{jeong2024,wen2024}. These recent models, however, evaluate premiums under the assumption that the specified baseline stochastic model is free of misspecification. We complement that literature by examining how linear credibility adapts when the baseline probability model itself is subject to distributional uncertainty.

In operations research and statistics, there are three main types of ambiguity sets used to specify model uncertainty \citep{kuhn2025}: moment sets \citep{scarf1958,delage2010,wiesemann2014}, optimal transport sets \citep{mohajerinesfahani2018,blanchet2019,blanchet2019rwpi,gao2023}, and divergence sets built on \citet{ali1966} and \citet{csiszar1967} \citep{bental2013,lam2016,duchi2021}. In statistical estimation, closely related work studies shrinkage and empirical Bayes estimators under distributional ambiguity, including Wasserstein shrinkage for covariance matrices \citep{nguyen2022}, minimax linear estimation under Wasserstein ambiguity \citep{nguyen2023}, and empirical Bayes shrinkage under prior moment ambiguity \citep{armstrong2022}. Actuaries have recently adopted these tools for optimal insurance under moment and Wasserstein ambiguity \citep{liu2022,xie2023,boonen2025} and for reverse stress testing of dynamic loss models \citep{kroell2024}. Applying distributionally robust optimization to the Bühlmann--Straub model involves three features not present in standard regression or shrinkage settings: unequal period exposures, separate between-risk and within-risk tail behaviour, and temporal drift in claim distributions, a setting examined by \citet{keehan2025} for general decision problems.

\section{Risk and moment ambiguity in linear credibility}\label{sec:moment}

Consider a single insurance contract observed over $T$ periods $t = 1, \dots, T$ with known positive exposure volumes $v_1, \dots, v_T > 0$ and total volume $v_\bullet = v_1 + \dots + v_T$. Let $\Theta$ be a random variable representing the policyholder's unobserved risk characteristics, which govern the distribution of the contract's claims across all $T$ periods. Conditional on $\Theta$, let $\mu(\Theta)$ denote the contract's hypothetical mean, or individual risk premium, with
\begin{equation}\label{eq:target}
\mu_0 = \E[\mu(\Theta)], \qquad \tau^2 = \Var\left(\mu(\Theta)\right) > 0,
\end{equation}
where $\mu_0 \in \R$ is the collective premium and $\tau^2$ is the between-risk variance of the hypothetical means. We denote the baseline Bühlmann--Straub model by $P_0$. Under $P_0$, the observed claim ratios $X_t$ (total claims per unit of exposure $v_t$) satisfy
\begin{equation}\label{eq:bs-model}
X_t = \mu(\Theta) + \varepsilon_t, \qquad t = 1, \dots, T,
\end{equation}
where the within-risk process errors satisfy $\E[\varepsilon_t \mid \Theta] = 0$ and $\E[\Var(\varepsilon_t \mid \Theta)] = \sigma^2 / v_t$ with expected process variance $\sigma^2 > 0$. Here $\mu(\Theta), \varepsilon_1, \dots, \varepsilon_T$ are pairwise uncorrelated, and we write $\kappa = \sigma^2 / \tau^2$ for the credibility coefficient.

Before introducing model ambiguity, we briefly re-derive the classical Bühlmann--Straub credibility estimator, since the steps in that derivation clarify the separate roles of risk and ambiguity in linear credibility. We consider inhomogeneous linear credibility estimators of the form
\begin{equation}\label{eq:estimator}
\widehat{\mu} = \mu_0 + c + \sum_{t=1}^T w_t (X_t - \mu_0), \qquad c \in \R, \quad w = (w_1, \dots, w_T)^\top \in \R^T,
\end{equation}
and denote the total weight on individual experience by $Z = w_1 + \dots + w_T$. Whenever $Z \neq 0$, we write $p_t = w_t / Z$ for the normalized period weights, so $p_1 + \dots + p_T = 1$. Under $P_0$, the expected squared error is
\begin{equation}\label{eq:nominal-risk}
R_0(c, w) = \E_{P_0}\left[(\widehat{\mu} - \mu(\Theta))^2\right] = c^2 + \tau^2(1 - Z)^2 + \sigma^2 \sum_{t=1}^T \frac{w_t^2}{v_t}.
\end{equation}

For any fixed total weight $Z$, the baseline expected squared error \eqref{eq:nominal-risk} is minimized when the period weights are proportional to exposure, $w_t = Z v_t / v_\bullet$ \citep{buhlmann2005}. When $c = 0$, the estimator reduces to
\begin{equation*}
\widehat{\mu} = (1 - Z)\mu_0 + Z \bar{X}_v, \qquad \bar{X}_v = \sum_{t=1}^T \frac{v_t}{v_\bullet} X_t,
\end{equation*}
so $\widehat{\mu}$ combines two imperfect predictors of $\mu(\Theta)$: the collective premium $\mu_0$ and the individual claim average $\bar{X}_v$.

We define the prediction errors of the collective premium and the individual claim average as
\begin{equation}\label{eq:two-errors}
U_C = \mu_0 - \mu(\Theta), \qquad U_I = \bar{X}_v - \mu(\Theta),
\end{equation}
so that $\widehat{\mu} - \mu(\Theta) = (1 - Z) U_C + Z U_I$. Under $P_0$, these two errors are centred and orthogonal, with $\E_{P_0}[U_C^2] = \tau^2$, $\E_{P_0}[U_I^2] = \sigma^2 / v_\bullet$, and $\E_{P_0}[U_C U_I] = 0$. The baseline risk therefore reduces to
\begin{equation*}
R_0(Z) = (1 - Z)^2 \tau^2 + Z^2 \frac{\sigma^2}{v_\bullet}.
\end{equation*}
This function is quadratic in $Z$, so one can minimize it directly to recover the classical estimator $\widehat{\mu}^{\mathrm{BS}}$ with $c^* = 0$ and
\begin{equation}\label{eq:classical-bs}
w_t^{\mathrm{BS}} = Z^{\mathrm{BS}} \frac{v_t}{v_\bullet}, \qquad Z^{\mathrm{BS}} = \frac{v_\bullet}{v_\bullet + \kappa}, \qquad R_{\mathrm{BS}} = \frac{\sigma^2}{v_\bullet + \kappa}.
\end{equation}

Decomposing the prediction error into $U_C$ and $U_I$ shows why actuaries must separate risk from model ambiguity, and collective uncertainty from individual claim uncertainty, before selecting a robust credibility rule. As summarized in Table~\ref{tab:risk-ambiguity}, classical credibility accounts only for baseline risk under $P_0$, whereas model ambiguity adds a second layer on each predictor together with possible dependence between their errors. One might expect that greater model uncertainty should always reduce reliance on individual experience, but that intuition is not accurate when there is ambiguity about the collective premium. Uncertainty about the collective premium or about how far policyholders deviate from the collective makes $\mu_0$ less reliable and therefore raises credibility. Conversely, uncertainty about individual claims (from reporting errors, unusual calendar years, or nonstationarity) makes $\bar{X}_v$ less reliable and lowers credibility. We must therefore keep the underlying risk $\mu(\Theta)$ distinct from observed claims $X_t$: ambiguity about $\mu(\Theta)$ makes individual history more informative, whereas ambiguity about $X_t$ makes it less informative.

\begin{table}[ht]
\centering
\setlength{\tabcolsep}{5pt}
\caption{Baseline risk, model ambiguity, and their effect on the minimax credibility weight $Z^*$ across the collective premium $\mu_0$, the individual claim average $\bar{X}_v$, and their joint error.}
\label{tab:risk-ambiguity}
\begin{tabular}{@{}llll@{}}
\toprule
Source & Baseline risk ($P_0$) & Model ambiguity & Effect on $Z^*$ \\
\midrule
Collective ($\mu_0$) & Between-risk $\tau^2$ & Bias in $\mu_0$ or uncertain $\tau^2$ & Raises $Z^*$ \\
Individual ($\bar{X}_v$) & Within-risk $\sigma^2 / v_\bullet$ & Claim shift or drift & Lowers $Z^*$ \\
Joint ($U_C, U_I$) & Uncorrelated ($\Corr = 0$) & $|\Corr(U_C, U_I)| \le \rho$ & Pushes to $0$ or $1$ \\
\bottomrule
\end{tabular}
\end{table}

When the baseline model $P_0$ is uncertain, an actuary can evaluate an estimator by its largest expected squared error over an ambiguity set $\cQ$ of plausible joint distributions $Q$ of $(\mu(\Theta), X_1, \dots, X_T)$. The central object of this paper is the minimax problem
\begin{equation}\label{eq:dro-problem}
\inf_{c \in \R,\, w \in \R^T} \sup_{Q \in \cQ} \E_Q\left[(\widehat{\mu} - \mu(\Theta))^2\right].
\end{equation}
Note that under an alternative distribution $Q \in \cQ$, historical claims $X_t$ may be biased relative to the true risk premium $\mu(\Theta)$, so $\E_Q[X_t \mid \Theta]$ can differ from $\mu(\Theta)$. The minimax problem \eqref{eq:dro-problem} still measures expected squared error against $\mu(\Theta)$.
As a baseline, let $\mathcal{P}_\perp$ denote the class of joint distributions $Q$ of $(\mu(\Theta), \varepsilon_1, \dots, \varepsilon_T)$ with finite second moments and centred, pairwise uncorrelated errors:
\begin{equation}\label{eq:orth-class}
\mathcal{P}_\perp = \left\{ Q \;\middle|\; \E_Q[\varepsilon_t] = 0,\; \Cov_Q\left(\mu(\Theta), \varepsilon_t\right) = 0,\; \Cov_Q(\varepsilon_s, \varepsilon_t) = 0 \text{ for } s \neq t \right\},
\end{equation}
and let $\cQ_{\mathrm{BS}}$ denote the baseline moment ambiguity set
\begin{equation}\label{eq:q-bs}
\cQ_{\mathrm{BS}} = \left\{ Q \in \mathcal{P}_\perp \;\middle|\; \E_Q[\mu(\Theta)] = \mu_0,\; \Var_Q\left(\mu(\Theta)\right) = \tau^2,\; \Var_Q(\varepsilon_t) = \frac{\sigma^2}{v_t} \right\}.
\end{equation}
Because the expected squared error in \eqref{eq:nominal-risk} depends only on these moments, solving \eqref{eq:dro-problem} over $\cQ_{\mathrm{BS}}$ recovers the classical estimator $\widehat{\mu}^{\mathrm{BS}}$ in \eqref{eq:intro-bs}.

To warm up, we first allow the collective premium and variance components $(\mu_0, \sigma^2, \tau^2)$ to vary within specified intervals. Fix a radius $\beta \ge 0$ around the collective premium and positive variance bounds $0 < \underline{\tau}^2 \le \overline{\tau}^2$ and $0 < \underline{\sigma}^2 \le \overline{\sigma}^2$, and define the moment interval set
\begin{equation}\label{eq:moment-intervals}
\cQ_{\mathrm{M}} = \left\{ Q \;\middle|\;
\begin{aligned}
&\mu_Q = \E_Q[\mu(\Theta)] \in [\mu_0 - \beta, \mu_0 + \beta], \qquad \Var_Q\left(\mu(\Theta)\right) \in [\underline{\tau}^2, \overline{\tau}^2], \\
&\Var_Q(\varepsilon_t) = \sigma_Q^2 / v_t \text{ with } \sigma_Q^2 \in [\underline{\sigma}^2, \overline{\sigma}^2]
\end{aligned}
\right\}.
\end{equation}
The moment ambiguity set is the intersection $\cQ_0 = \mathcal{P}_\perp \cap \cQ_{\mathrm{M}}$.

\begin{proposition}\label{prop:moment-box}
Among all inhomogeneous linear estimators \eqref{eq:estimator}, the unique minimax estimator solving \eqref{eq:dro-problem} over $\cQ_0 = \mathcal{P}_\perp \cap \cQ_{\mathrm{M}}$ has $c^* = 0$, classical normalized period weights $p_t^* = v_t / v_\bullet$, and credibility weight
\begin{equation}\label{eq:z-box}
Z^* = \frac{v_\bullet}{v_\bullet + \kappa^*}, \qquad \kappa^* = \frac{\overline{\sigma}^2}{\overline{\tau}^2 + \beta^2}.
\end{equation}
In particular, when $\beta = 0$, $\overline{\tau}^2 = \tau^2$, and $\overline{\sigma}^2 = \sigma^2$, the classical estimator $\widehat{\mu}^{\mathrm{BS}}$ is uniquely minimax over all distributions in $\mathcal{P}_\perp$ sharing the moments $(\mu_0, \sigma^2, \tau^2)$.
\end{proposition}

\begin{proof}
Under any $Q \in \cQ_0$, we expand the estimation error as
\begin{equation*}
\widehat{\mu} - \mu(\Theta) = c + (Z - 1)(\mu_Q - \mu_0) + (Z - 1)\left(\mu(\Theta) - \mu_Q\right) + \sum_{t=1}^T w_t \varepsilon_t.
\end{equation*}
Because $\mu(\Theta) - \mu_Q$ and $\varepsilon_1, \dots, \varepsilon_T$ are centred and pairwise uncorrelated, we take expectations to obtain
\begin{equation*}
\E_Q\left[(\widehat{\mu} - \mu(\Theta))^2\right] = \left(c + (Z - 1)(\mu_Q - \mu_0)\right)^2 + \Var_Q\left(\mu(\Theta)\right)(1 - Z)^2 + \sigma_Q^2 \sum_{t=1}^T \frac{w_t^2}{v_t}.
\end{equation*}
The first term attains its maximum $(|c| + \beta|1 - Z|)^2$ over $\mu_Q \in [\mu_0 - \beta, \mu_0 + \beta]$ when $\mu_Q - \mu_0 \in \{-\beta, \beta\}$ takes the sign of $c(Z - 1)$, and the variance terms attain their maxima at $\overline{\tau}^2$ and $\overline{\sigma}^2$. Thus the worst-case risk equals
\begin{equation*}
(|c| + \beta|1 - Z|)^2 + \overline{\tau}^2(1 - Z)^2 + \overline{\sigma}^2 \sum_{t=1}^T \frac{w_t^2}{v_t}.
\end{equation*}
Every choice of $c \neq 0$ strictly increases $(|c| + \beta|1 - Z|)^2$, so $c^* = 0$ is uniquely optimal. The remaining objective is $(\overline{\tau}^2 + \beta^2)(1 - Z)^2 + \overline{\sigma}^2 \sum_{t=1}^T w_t^2 / v_t$. For fixed $Z$, by the Cauchy--Schwarz inequality, $\sum_{t=1}^T w_t^2 / v_t$ attains its unique minimum $Z^2 / v_\bullet$ at $w_t = Z v_t / v_\bullet$. We set the derivative of $(\overline{\tau}^2 + \beta^2)(1 - Z)^2 + (\overline{\sigma}^2 / v_\bullet) Z^2$ with respect to $Z$ equal to zero and obtain \eqref{eq:z-box}. When $\beta = 0$, $\overline{\tau}^2 = \tau^2$, and $\overline{\sigma}^2 = \sigma^2$, we recover $\widehat{\mu}^{\mathrm{BS}}$ from \eqref{eq:z-box}.
\end{proof}

Proposition~\ref{prop:moment-box} gives us a useful way to understand how model ambiguity affects credibility. Let $R_C = \tau^2$ and $R_I = \sigma^2 / v_\bullet$ denote the baseline collective and individual prediction risks. Suppose that the baseline variances satisfy $\tau^2 \le \overline{\tau}^2$ and $\sigma^2 \le \overline{\sigma}^2$, and let $A_C = (\overline{\tau}^2 - \tau^2) + \beta^2 \ge 0$ and $A_I = (\overline{\sigma}^2 - \sigma^2) / v_\bullet \ge 0$ denote the additional worst-case squared error on each predictor due to model ambiguity. The worst-case risk in Proposition~\ref{prop:moment-box} equals $(1 - Z)^2(R_C + A_C) + Z^2(R_I + A_I)$, and \eqref{eq:z-box} becomes
\begin{equation}\label{eq:risk-amb-decomp}
Z^* = \frac{R_C + A_C}{R_C + R_I + A_C + A_I} = (1 - \omega) Z_R + \omega Z_A, \qquad \omega = \frac{A_C + A_I}{R_C + R_I + A_C + A_I},
\end{equation}
where $Z_R = R_C / (R_C + R_I) = Z^{\mathrm{BS}}$ and $Z_A = A_C / (A_C + A_I)$ whenever $A_C + A_I > 0$. Thus $Z^*$ is itself a credibility-weighted combination of the risk allocation $Z_R$ and the ambiguity allocation $Z_A$. Specifically,
\begin{equation}\label{eq:rel-amb}
Z^* > Z^{\mathrm{BS}} \quad\text{if and only if}\quad \frac{A_C}{R_C} > \frac{A_I}{R_I}.
\end{equation}
Notice that the equivalence in \eqref{eq:rel-amb} shows that greater parameter uncertainty does not automatically justify shrinking $Z^*$ toward the collective premium. If collective and individual uncertainty expand in the same proportion ($A_C / R_C = A_I / R_I$), then $Z^* = Z^{\mathrm{BS}}$ and classical credibility remains minimax optimal. When collective ambiguity dominates (for instance, when the collective premium has potential bias $\beta > 0$), the minimax estimator places greater weight on individual history rather than less. To set robust credibility weights under parameter uncertainty, actuaries must therefore compare the relative ambiguity-to-risk ratios of both predictors.

The separable formula \eqref{eq:risk-amb-decomp} relies on orthogonality between $U_C$ and $U_I$. In practice, however, reporting and coverage features can link the errors of the two predictors. Under-reporting, bonus hunger, or policy limits can pull observed claims closer to or further from the collective average for higher-risk contracts, so $\mu(\Theta)$ and $\bar{X}_v - \mu(\Theta)$ are no longer uncorrelated. Because $U_C = \mu_0 - \mu(\Theta)$ and $U_I = \bar{X}_v - \mu(\Theta)$, this dependence produces nonzero correlation between $U_C$ and $U_I$. Dependence between the two predictor errors introduces a third source of ambiguity absent from classical credibility. If we hold the period weights fixed at $v_t / v_\bullet$, for any joint distribution $Q$ of $(U_C, U_I)$, the expected squared error of $\widehat{\mu} = \mu_0 + c + Z(\bar{X}_v - \mu_0)$ expands as
\begin{equation*}
\E_Q\left[(\widehat{\mu} - \mu(\Theta))^2\right] = c^2 + (1 - Z)^2 \E_Q[U_C^2] + Z^2 \E_Q[U_I^2] + 2 Z(1 - Z) \E_Q[U_C U_I].
\end{equation*}
The cross term $2Z(1 - Z)\E_Q[U_C U_I]$ determines the reduction in prediction error variance from combining the two predictors. To study the impact of dependence uncertainty, fix a correlation bound $\rho \in [0, 1)$ and define the ambiguity set of joint distributions $Q$ of $(U_C, U_I)$ with baseline marginal moments:
\begin{equation}\label{eq:dep-set}
\cQ_\rho = \left\{ Q \;\middle|\; \E_Q[U_C] = \E_Q[U_I] = 0,\; \E_Q[U_C^2] = \tau^2,\; \E_Q[U_I^2] = \frac{\sigma^2}{v_\bullet},\; |\Corr_Q(U_C, U_I)| \le \rho \right\}.
\end{equation}

\begin{proposition}\label{prop:dependence-pol}
Set $s = \sqrt{v_\bullet / \kappa}$. Among all linear combinations $\widehat{\mu} = \mu_0 + c + Z(\bar{X}_v - \mu_0)$ with $c, Z \in \R$, the unique minimax estimator over $\cQ_\rho$ in \eqref{eq:dep-set} has $c^* = 0$ and credibility weight
\begin{equation}\label{eq:z-dep}
Z^*(\rho) = \begin{cases}
0, & \rho \ge s, \\
\dfrac{s(s - \rho)}{s^2 - 2\rho s + 1}, & \rho < \min(s, 1 / s), \\[10pt]
1, & \rho \ge 1 / s.
\end{cases}
\end{equation}
\end{proposition}

\begin{proof}
Under any $Q \in \cQ_\rho$, the expected squared error is
\begin{equation*}
\E_Q\left[(\widehat{\mu} - \mu(\Theta))^2\right] = c^2 + (1 - Z)^2 \tau^2 + Z^2 \frac{\sigma^2}{v_\bullet} + 2 Z(1 - Z) \E_Q[U_C U_I].
\end{equation*}
By the correlation bound in \eqref{eq:dep-set}, we have $|\E_Q[U_C U_I]| \le \rho \tau \sigma / \sqrt{v_\bullet}$. Since $\rho < 1$, the extreme covariances $\pm \rho \tau \sigma / \sqrt{v_\bullet}$ are attained by zero-mean bivariate distributions with positive definite covariance matrices. Taking the supremum over $Q \in \cQ_\rho$ therefore yields
\begin{equation*}
\sup_{Q \in \cQ_\rho} \E_Q\left[(\widehat{\mu} - \mu(\Theta))^2\right] = c^2 + (1 - Z)^2 \tau^2 + Z^2 \frac{\sigma^2}{v_\bullet} + 2\rho |Z(1 - Z)| \frac{\tau \sigma}{\sqrt{v_\bullet}}.
\end{equation*}
Any choice of $c \neq 0$ strictly increases this objective, so $c^* = 0$ is uniquely optimal.

Next, observe that any minimizer must lie in $[0, 1]$. Indeed, for $Z < 0$, the objective is strictly larger than at $Z = 0$ (which gives $\tau^2$), and for $Z > 1$, the objective is strictly larger than at $Z = 1$ (which gives $\sigma^2 / v_\bullet$). On $[0, 1]$, we have $|Z(1 - Z)| = Z(1 - Z)$, so the objective reduces to
\begin{equation*}
g(Z) = (1 - Z)^2 \tau^2 + Z^2 \frac{\sigma^2}{v_\bullet} + 2\rho Z(1 - Z) \frac{\tau \sigma}{\sqrt{v_\bullet}}.
\end{equation*}
Its second derivative is
\begin{equation*}
g''(Z) = 2\left(\tau - \frac{\sigma}{\sqrt{v_\bullet}}\right)^2 + 4(1 - \rho)\frac{\tau \sigma}{\sqrt{v_\bullet}} > 0,
\end{equation*}
so $g$ is strictly convex on $[0, 1]$.

Substituting $\tau = s \sigma / \sqrt{v_\bullet}$ into $g'(Z)$ gives
\begin{equation*}
g'(Z) = \frac{2\sigma^2}{v_\bullet}\left[(s^2 - 2\rho s + 1)Z - s(s - \rho)\right].
\end{equation*}
At the endpoints, $g'(0) \ge 0$ holds if and only if $\rho \ge s$, in which case $Z^*(\rho) = 0$. Similarly, $g'(1) \le 0$ holds if and only if $\rho \ge 1 / s$, in which case $Z^*(\rho) = 1$. When $\rho < \min(s, 1 / s)$, we have $g'(0) < 0 < g'(1)$, and solving $g'(Z) = 0$ gives the unique interior minimizer in \eqref{eq:z-dep}.
\end{proof}

By Proposition~\ref{prop:dependence-pol}, dependence ambiguity pushes the minimax credibility weight away from $1/2$ toward zero or one. Because $Z^{\mathrm{BS}} = s^2 / (s^2 + 1)$, direct algebra in the interior region $\rho < \min(s, 1/s)$ gives
\begin{equation*}
Z^*(\rho) - Z^{\mathrm{BS}} = \frac{\rho s (s^2 - 1)}{(s^2 + 1)(s^2 - 2\rho s + 1)}.
\end{equation*}
When individual experience has lower risk than the collective premium ($Z^{\mathrm{BS}} > 1/2$, so $s > 1$), positive correlation increases $Z^*(\rho)$ until it reaches $1$ at $\rho = \sqrt{\kappa / v_\bullet}$. When the collective premium has lower risk ($Z^{\mathrm{BS}} < 1/2$, so $s < 1$), positive correlation decreases $Z^*(\rho)$ until it reaches $0$ at $\rho = \sqrt{v_\bullet / \kappa}$. When $Z^{\mathrm{BS}} = 1/2$, the weight stays at $1/2$ for all $\rho \in [0, 1)$.

\begin{figure}[ht]
\centering
\includegraphics{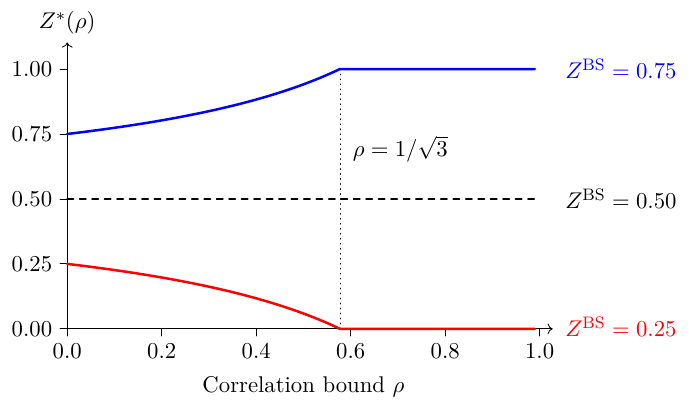}
\caption{Shift of the minimax credibility weight $Z^*(\rho)$ away from $1/2$ toward $0$ or $1$ under predictor dependence uncertainty in Proposition~\ref{prop:dependence-pol}.}
\label{fig:dep-polarization}
\end{figure}

In Figure~\ref{fig:dep-polarization}, we illustrate this shift toward extreme credibility weights. Classical credibility avoids the endpoints $0$ and $1$ because combining two predictors with orthogonal errors always reduces prediction error variance. When $U_C$ and $U_I$ are dependent, that variance reduction disappears. By Proposition~\ref{prop:dependence-pol}, combining both predictors is no longer optimal once $\rho$ is large enough: the minimax estimator assigns zero weight to the less accurate predictor and places full weight on whichever predictor has smaller marginal risk.

\begin{remark}\label{rem:bayesian-link}
Let us relate the minimax problem \eqref{eq:dro-problem} to Bayesian credibility. A standard Bayesian model, even with a hyperprior over model parameters, reduces to a single joint distribution $P_0$ of $(\Theta, X_1, \dots, X_T)$ and therefore captures risk, not model ambiguity. Under conjugate exponential dispersion families, the exact Bayes premium $\E_{P_0}[\mu(\Theta) \mid X_1, \dots, X_T]$ coincides with $\widehat{\mu}^{\mathrm{BS}}$ \citep{jewell1974} and belongs to the baseline risk column of Table~\ref{tab:risk-ambiguity}. Robust Bayesian formulations, including gamma-minimax credibility \citep{eichenauer1988,gomezdeniz2009} and imprecise credibility \citep{hong2022}, introduce ambiguity by varying the prior distribution of $\Theta$ while holding the conditional claim distribution fixed. In Table~\ref{tab:risk-ambiguity}, that prior ambiguity affects only the collective premium row and preserves the sufficiency of $\bar{X}_v$ for exponential dispersion families. When distributions $Q \in \cQ$ also differ from $P_0$ in their conditional claim distributions or in the dependence between predictors, uncertainty affects both predictors as well as the dependence between their errors.
\end{remark}

\section{Exposure capping under Wasserstein ambiguity}\label{sec:wasserstein}

In a moment ambiguity set, the only constraints are on the first and second moments, with no restriction on the shape of the distribution. A second approach in distributionally robust optimization centres uncertainty directly around the full baseline joint distribution $P_0$ of $(\mu(\Theta), X_1, \dots, X_T)$ and includes any alternative distribution $Q$ formed from $P_0$ by shifting claim outcomes at bounded average cost. A Wasserstein perturbation moves probability mass across claim values and can therefore generate claim ratios outside the support of $P_0$.

Formally, write $M = \mu(\Theta)$ and $X = (X_1, \dots, X_T)^\top$. For a distance $d$ on $\R^{T+1}$ and order $q \ge 1$, the Wasserstein ball of radius $\varepsilon \ge 0$ around $P_0$ contains all distributions $Q$ of $(M', X')$ on $\R^{T+1}$ admitting a coupling $\pi \in \Pi(P_0, Q)$ such that
\begin{equation*}
\E_\pi\left[d\left((M', X'), (M, X)\right)^q\right] \le \varepsilon^q.
\end{equation*}
Note that choosing $q = 1$ leads to an infinite worst-case expected squared error, because the quadratic loss grows faster than the linear transport cost. The natural choice for linear credibility under squared error is therefore quadratic transport ($q = 2$).

We define the weighted Wasserstein ball of order two around $P_0$ with positive weights $\alpha \in (0, \infty]$ on the target $M$ and $\gamma_1, \dots, \gamma_T \in (0, \infty]$ on the observations $X_1, \dots, X_T$:
\begin{equation}\label{eq:w2-ball}
\cQ_{\cW_2}(\varepsilon) = \left\{ Q \;\middle|\; \inf_{\pi \in \Pi(P_0, Q)} \E_\pi\left[\alpha(M' - M)^2 + \sum_{t=1}^T \gamma_t (X_t' - X_t)^2\right] \le \varepsilon^2 \right\},
\end{equation}
where $\alpha = \infty$ enforces $M' = M$ almost surely (with $1 / \alpha = 0$) and $\gamma_t = \infty$ enforces $X_t' = X_t$ almost surely (with $1 / \gamma_t = 0$). When we separate the target weight $\alpha$ from the observation weights $\gamma_t$, we track directly whether transport uncertainty affects the target $M = \mu(\Theta)$ or the historical claim ratios $X_t$.

\begin{theorem}\label{thm:w2-exact}
For any linear estimator $(c, w)$ and $\varepsilon \ge 0$,
\begin{equation}\label{eq:w2-risk}
\sup_{Q \in \cQ_{\cW_2}(\varepsilon)} \E_Q\left[(\widehat{\mu} - \mu(\Theta))^2\right] = \left(\sqrt{R_0(c, w)} + \varepsilon \sqrt{\frac{1}{\alpha} + \sum_{t=1}^T \frac{w_t^2}{\gamma_t}}\right)^2.
\end{equation}
In particular, every minimax linear estimator over $\cQ_{\cW_2}(\varepsilon)$ has $c^* = 0$.
\end{theorem}

\begin{proof}
Write $U = \widehat{\mu} - M$ under $P_0$, so $\E_{P_0}[U^2] = R_0(c, w) \ge R_{\mathrm{BS}} > 0$. For any coupling $((M, X), (M', X'))$ with transport cost at most $\varepsilon^2$, write $\widehat{\mu}' = \mu_0 + c + \sum_{t=1}^T w_t (X_t' - \mu_0)$ and set
\begin{equation*}
\Delta = (\widehat{\mu}' - M') - U = \sum_{t=1}^T w_t(X_t' - X_t) - (M' - M).
\end{equation*}
Applying the Cauchy--Schwarz inequality pointwise to this weighted sum gives
\begin{equation*}
\Delta^2 \le \left(\frac{1}{\alpha} + \sum_{t=1}^T \frac{w_t^2}{\gamma_t}\right)\left(\alpha(M' - M)^2 + \sum_{t=1}^T \gamma_t(X_t' - X_t)^2\right).
\end{equation*}
Taking expectations under $\pi$ yields $(\E_\pi[\Delta^2])^{1/2} \le \varepsilon\sqrt{\alpha^{-1} + \sum_{t=1}^T w_t^2 / \gamma_t}$. By the $L^2$ triangle inequality,
\begin{equation*}
\left(\E_\pi[(U + \Delta)^2]\right)^{1/2} \le \left(\E_{P_0}[U^2]\right)^{1/2} + \left(\E_\pi[\Delta^2]\right)^{1/2} \le \sqrt{R_0(c, w)} + \varepsilon\sqrt{\frac{1}{\alpha} + \sum_{t=1}^T \frac{w_t^2}{\gamma_t}}.
\end{equation*}
Squaring both sides establishes the upper bound in \eqref{eq:w2-risk}.

To prove attainment, if $\alpha^{-1} + \sum_{t=1}^T w_t^2 / \gamma_t = 0$, then $Q = P_0$ attains equality. Otherwise, set
\begin{equation*}
s = \frac{\varepsilon}{\sqrt{R_0(c, w)\left(\alpha^{-1} + \sum_{t=1}^T w_t^2 / \gamma_t\right)}},
\end{equation*}
and define the shifted variables $M' = M - (s / \alpha) U$ and $X_t' = X_t + (s w_t / \gamma_t) U$ for $t = 1, \dots, T$. Direct calculation verifies that the transport cost equals $s^2 R_0(c, w)(\alpha^{-1} + \sum_{t=1}^T w_t^2 / \gamma_t) = \varepsilon^2$ and that
\begin{equation*}
\widehat{\mu}' - M' = \left(1 + s\left(\frac{1}{\alpha} + \sum_{t=1}^T \frac{w_t^2}{\gamma_t}\right)\right) U = \left(1 + \frac{\varepsilon}{\sqrt{R_0(c, w)}}\sqrt{\frac{1}{\alpha} + \sum_{t=1}^T \frac{w_t^2}{\gamma_t}}\right) U.
\end{equation*}
Taking the second moment attains \eqref{eq:w2-risk}. Finally, because $R_0(c, w) = c^2 + R_0(0, w)$ increases strictly in $|c|$ and the penalty term does not depend on $c$, any minimax estimator must have $c^* = 0$.
\end{proof}

Notice that target uncertainty and observation uncertainty behave asymmetrically in \eqref{eq:w2-risk}. When transport affects only the target ($\alpha = 1$, $\gamma_t = \infty$ for all $t$), the square root of \eqref{eq:w2-risk} equals $\sqrt{R_0(c, w)} + \varepsilon$. Because that extra term does not depend on $w$, $\widehat{\mu}^{\mathrm{BS}}$ remains uniquely minimax for every $\varepsilon \ge 0$. This invariance contrasts with the collective ambiguity row of Table~\ref{tab:risk-ambiguity}, where perturbations to $\mu(\Theta)$ also shift the observed claim ratios $X_t = \mu(\Theta) + \varepsilon_t$ and therefore make individual experience more informative. Shifting the target coordinate $M$ without moving $X_1, \dots, X_T$ adds the same error to both predictors, so the optimal credibility weight does not change. When transport affects the historical observations instead, the penalty $\varepsilon\sqrt{\sum_{t=1}^T w_t^2 / \gamma_t}$ directly inflates within-risk uncertainty and lowers reliance on individual experience. This penalty extends the result of \citet{blanchet2019rwpi}, who showed that quadratic Wasserstein ambiguity in linear regression is equivalent to adding a norm penalty to the root mean squared error, to the unequal exposure weights of credibility theory. If perturbation costs scale with exposure volume ($\gamma_t = v_t$), classical exposure proportions remain minimax optimal and total credibility shrinks in closed form.

\begin{corollary}\label{cor:w2-scaled}
Over $\cQ_{\cW_2}(\varepsilon)$ with $\alpha = \infty$ and $\gamma_t = v_t$, the unique minimax linear estimator has $c^* = 0$, $p_t^* = v_t / v_\bullet$, and credibility weight
\begin{equation}\label{eq:z-w2-scaled}
Z^* = \begin{cases}
\dfrac{v_\bullet}{v_\bullet + \kappa} - \dfrac{\varepsilon \sqrt{\kappa v_\bullet}}{(v_\bullet + \kappa)\sqrt{\tau^2 v_\bullet + \sigma^2 - \varepsilon^2}}, & 0 \le \varepsilon < \tau\sqrt{v_\bullet}, \\[12pt]
0, & \varepsilon \ge \tau\sqrt{v_\bullet}.
\end{cases}
\end{equation}
\end{corollary}

\begin{proof}
Setting $\alpha = \infty$, $\gamma_t = v_t$, and $c = 0$ in \eqref{eq:w2-risk}, the square root of the worst-case risk reduces to
\begin{equation*}
\sqrt{\tau^2(1 - Z)^2 + \sigma^2 \sum_{t=1}^T \frac{w_t^2}{v_t}} + \varepsilon \sqrt{\sum_{t=1}^T \frac{w_t^2}{v_t}}.
\end{equation*}
For fixed $Z$, both terms increase in $\sum_{t=1}^T w_t^2 / v_t$, which attains its unique minimum $Z^2 / v_\bullet$ at $w_t = Z v_t / v_\bullet$ by the Cauchy--Schwarz inequality. The problem therefore reduces to minimizing
\begin{equation*}
f(Z) = \sqrt{R_0(Z)} + \frac{\varepsilon}{\sqrt{v_\bullet}} |Z|, \qquad R_0(Z) = \tau^2(1 - Z)^2 + \frac{\sigma^2}{v_\bullet} Z^2.
\end{equation*}
For any $Z < 0$, we have $R_0(-Z) < R_0(Z)$, so $f(-Z) < f(Z)$ and any minimizer satisfies $Z \ge 0$.

For $Z \in (0, \infty)$, direct differentiation gives
\begin{equation*}
f'(Z) = \frac{(\tau^2 + \sigma^2 / v_\bullet) Z - \tau^2}{\sqrt{R_0(Z)}} + \frac{\varepsilon}{\sqrt{v_\bullet}}, \qquad f''(Z) = \frac{\tau^2 \sigma^2 / v_\bullet}{R_0(Z)^{3/2}} > 0.
\end{equation*}
Hence $f'$ is strictly increasing on $[0, \infty)$, with $f'(0^+) = -\tau + \varepsilon / \sqrt{v_\bullet}$ and $\lim_{Z \to \infty} f'(Z) > 0$. If $\varepsilon \ge \tau \sqrt{v_\bullet}$, then $f'(Z) > 0$ for all $Z > 0$, so $Z^* = 0$ is uniquely optimal.

If $0 \le \varepsilon < \tau \sqrt{v_\bullet}$, then $f'(0^+) < 0$ and the unique root lies in $(0, Z^{\mathrm{BS}}]$. Setting $a = \tau^2 + \sigma^2 / v_\bullet$, we write $R_0(Z) = R_{\mathrm{BS}} + a(Z^{\mathrm{BS}} - Z)^2$, so the first-order condition $f'(Z) = 0$ becomes
\begin{equation*}
a(Z^{\mathrm{BS}} - Z) = \frac{\varepsilon}{\sqrt{v_\bullet}}\sqrt{R_{\mathrm{BS}} + a(Z^{\mathrm{BS}} - Z)^2}.
\end{equation*}
Squaring both sides and solving for $Z^{\mathrm{BS}} - Z \ge 0$ yields
\begin{equation*}
Z^{\mathrm{BS}} - Z^* = \sqrt{\frac{\varepsilon^2 R_{\mathrm{BS}}}{a(a v_\bullet - \varepsilon^2)}} = \frac{\varepsilon \sqrt{\kappa v_\bullet}}{(v_\bullet + \kappa)\sqrt{\tau^2 v_\bullet + \sigma^2 - \varepsilon^2}},
\end{equation*}
which proves \eqref{eq:z-w2-scaled}.
\end{proof}

When $\gamma_t = v_t$, a unit shift in a high-volume period is proportionally more costly than a unit shift in a small-volume period, so within-risk uncertainty scales uniformly across all periods. However, this scaling assumption is often unrealistic in practice. A single anomalous calendar year, a reporting change, or a catastrophe can distort a large-volume year just as easily as a small one, and its distortion does not shrink as exposure grows. To protect experience rating against anomalies in a single period, one can instead set $\gamma_t = 1$, so that perturbing any period incurs the same cost regardless of exposure size. As we show next, this change introduces a within-risk penalty $\lambda^*$ in every period that does not depend on the exposure volume.

\begin{theorem}\label{thm:w2-unweighted}
Over $\cQ_{\cW_2}(\varepsilon)$ with $\alpha = \infty$ and $\gamma_t = 1$, the unique minimax linear estimator has $c^* = 0$. If $\varepsilon \ge \tau\sqrt{T}$, then $w^* = 0$. If $0 < \varepsilon < \tau\sqrt{T}$, then $w_t^* = Z^* p_t^*$ with
\begin{equation}\label{eq:w2-cap}
p_t^* = \frac{a_t(\lambda^*)}{a_\bullet(\lambda^*)}, \qquad Z^* = \frac{\tau^2 a_\bullet(\lambda^*)}{1 + \tau^2 a_\bullet(\lambda^*)},
\end{equation}
where $a_t(\lambda) = v_t / (\sigma^2 + \lambda v_t)$, $a_\bullet(\lambda) = \sum_{t=1}^T a_t(\lambda)$, and $\lambda^* > 0$ uniquely solves
\begin{equation}\label{eq:phi-root}
\frac{\lambda^2 \sum_{t=1}^T a_t(\lambda)^2}{\tau^{-2} + \sum_{t=1}^T (\sigma^2 / v_t) a_t(\lambda)^2} = \varepsilon^2.
\end{equation}
\end{theorem}

\begin{proof}
By Theorem~\ref{thm:w2-exact}, we set $c^* = 0$ and minimize $F(w) = \sqrt{R_0(0, w)} + \varepsilon \|w\|_2$ over $w \in \R^T$, where $\|w\|_2 = (\sum_{t=1}^T w_t^2)^{1/2}$ denotes the Euclidean norm. Because $F$ is continuous and $F(w) \ge \varepsilon \|w\|_2 \to \infty$ as $\|w\|_2 \to \infty$, a global minimizer $w^* \in \R^T$ exists.

For any $w \neq 0$, we have $\sum_{t=1}^T w_t^2 / v_t > 0$, so $\sqrt{R_0(0, w)} > \tau|1 - Z|$. By the Cauchy--Schwarz inequality, $|Z| \le \sqrt{T} \|w\|_2$. When $\varepsilon \ge \tau \sqrt{T}$, we combine these two bounds and obtain
\begin{equation*}
F(w) > \tau|1 - Z| + \frac{\varepsilon}{\sqrt{T}}|Z| \ge \tau\left(|1 - Z| + |Z|\right) \ge \tau = F(0)
\end{equation*}
for every $w \neq 0$. Thus $w^* = 0$ is the unique global minimizer.

Assume now that $0 < \varepsilon < \tau\sqrt{T}$. Let $\ones = (1, \dots, 1)^\top \in \R^T$. We evaluate $F$ at the constant vector $w = s\ones$ for $s > 0$ to obtain
\begin{equation*}
F(s\ones) = \sqrt{\tau^2(1 - Ts)^2 + \sigma^2 s^2 \sum_{t=1}^T v_t^{-1}} + \varepsilon \sqrt{T} s = \tau - (\tau\sqrt{T} - \varepsilon)\sqrt{T}\, s + O(s^2),
\end{equation*}
which is strictly smaller than $\tau = F(0)$ for sufficiently small $s > 0$. Therefore any global minimizer satisfies $w^* \neq 0$. At any nonzero vector $w$, both $\sqrt{R_0(0, w)}$ and $\|w\|_2$ are continuously differentiable, so every partial derivative of $F$ must vanish at $w^*$:
\begin{equation*}
\frac{-\tau^2(1 - Z^*) + (\sigma^2 / v_t) w_t^*}{\sqrt{R_0(0, w^*)}} + \varepsilon \frac{w_t^*}{\|w^*\|_2} = 0, \qquad t = 1, \dots, T.
\end{equation*}
Define $\lambda^* = \varepsilon \sqrt{R_0(0, w^*)} / \|w^*\|_2 > 0$. We multiply by $\sqrt{R_0(0, w^*)}$ and solve for $w_t^*$ to get
\begin{equation*}
w_t^* = \tau^2 (1 - Z^*) \frac{v_t}{\sigma^2 + \lambda^* v_t} = \tau^2 (1 - Z^*) a_t(\lambda^*).
\end{equation*}
We sum over $t = 1, \dots, T$ to get $Z^* = \tau^2 (1 - Z^*) a_\bullet(\lambda^*)$, which yields \eqref{eq:w2-cap} with $1 - Z^* = \left(1 + \tau^2 a_\bullet(\lambda^*)\right)^{-1} > 0$.

Next, substituting $w_t^* = \tau^2(1 - Z^*) a_t(\lambda^*)$ into the identity $(\lambda^*)^2 \|w^*\|_2^2 = \varepsilon^2 R_0(0, w^*)$ and dividing both sides by $\tau^4 (1 - Z^*)^2 > 0$ yields
\begin{equation*}
(\lambda^*)^2 \sum_{t=1}^T a_t(\lambda^*)^2 = \varepsilon^2 \left(\frac{1}{\tau^2} + \sum_{t=1}^T \frac{\sigma^2}{v_t} a_t(\lambda^*)^2\right),
\end{equation*}
which is \eqref{eq:phi-root}. As $\lambda$ increases from $0$ to $\infty$, each numerator term $\lambda a_t(\lambda) = \lambda v_t / (\sigma^2 + \lambda v_t)$ increases strictly from $0$ to $1$, while each denominator term $a_t(\lambda)$ decreases strictly from $v_t / \sigma^2$ to $0$. Hence the left side of \eqref{eq:phi-root} increases strictly from $0$ to $\tau^2 T$, so \eqref{eq:phi-root} admits a unique root $\lambda^* > 0$. Because a global minimizer exists, cannot equal $0$, and there is only one nonzero stationary point, \eqref{eq:w2-cap} is the unique global minimizer.
\end{proof}

Theorem~\ref{thm:w2-unweighted} has a simple interpretation. In classical credibility, period $t$ receives weight proportional to its exposure $v_t$ because its within-risk variance is $\sigma^2 / v_t$. As $v_t$ grows, this variance approaches zero, so a single year with very large exposure can receive almost all of the weight in $\bar{X}_v$, even if that year was affected by an unusual event or a reporting change.

Under Theorem~\ref{thm:w2-unweighted}, we can write the estimator in \eqref{eq:w2-cap} in the classical Bühlmann--Straub form by replacing each exposure $v_t$ with the effective exposure
\begin{equation*}
\tilde{v}_t = \sigma^2 a_t(\lambda^*) = \frac{v_t}{1 + (\lambda^* / \sigma^2) v_t}.
\end{equation*}
Equivalently, the within-risk variance $\sigma^2 / v_t$ of period $t$ is replaced by $\sigma^2 / v_t + \lambda^*$. When $v_t$ is small relative to $\sigma^2 / \lambda^*$, the effective exposure is close to $v_t$, so small years are weighted much as in classical credibility. For the multiplier $\lambda^*$ solving \eqref{eq:phi-root}, every period's effective exposure is bounded above by $\sigma^2 / \lambda^*$. Because $\lambda^*$ depends on the exposure profile $v$, this cap adjusts with the contract's volumes and keeps a single period's effective exposure bounded as $v_t$ grows whenever $\varepsilon$ is sufficiently large. In contrast to Corollary~\ref{cor:w2-scaled}, which lowers the total credibility weight $Z^*$ while keeping the relative period weights $v_t / v_\bullet$ unchanged, Theorem~\ref{thm:w2-unweighted} caps the influence of large years directly. As $\varepsilon$ approaches $\tau\sqrt{T}$, the normalized period weights $p_t^*$ move toward $1 / T$, so that under large ambiguity every historical period is weighted equally rather than in proportion to its exposure. Note that exposure capping comes from measuring transport cost on claim ratios ($\gamma_t = 1$). When transport costs scale with exposure ($\gamma_t = v_t$), classical exposure weights remain optimal by Corollary~\ref{cor:w2-scaled}. If transport instead acts on aggregate claims $v_t X_t$ (which sets $\gamma_t = v_t^2$), larger years receive even more weight than under classical credibility.

\begin{figure}[ht]
\centering
\includegraphics{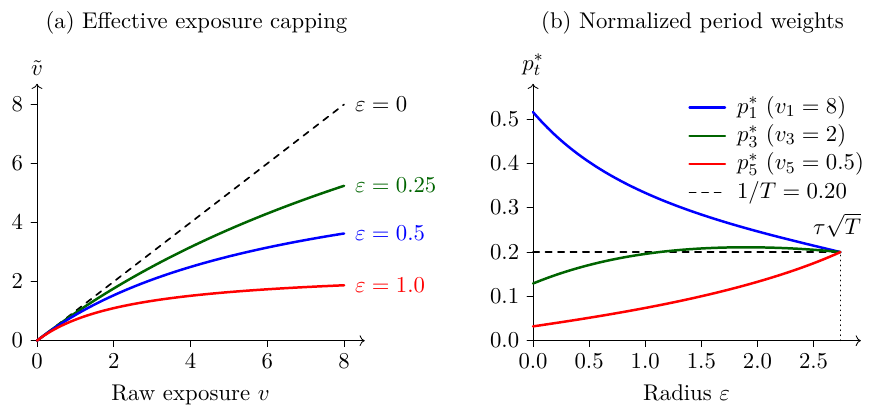}
\caption{Effective exposure and normalized period weights under $\cQ_{\cW_2}(\varepsilon)$ with $\gamma_t = 1$ on $v = (8.0, 4.0, 2.0, 1.0, 0.5)$ with $\sigma^2 = 4.0$ and $\tau^2 = 1.5$.}
\label{fig:w2-capping}
\end{figure}

We illustrate both effects in Figure~\ref{fig:w2-capping} for a five-year contract with $\sigma^2 = 4.0$, $\tau^2 = 1.5$, and exposures $v = (8.0, 4.0, 2.0, 1.0, 0.5)$. In Panel~(a) of Figure~\ref{fig:w2-capping}, holding $\lambda^*$ fixed at its value for this contract, effective exposure $\tilde{v}$ grows linearly with $v$ under classical credibility, whereas under $\cQ_{\cW_2}(\varepsilon)$ with $\gamma_t = 1$ it levels off at a cap that tightens as $\varepsilon$ increases. In Panel~(b) of Figure~\ref{fig:w2-capping}, shown for periods $t \in \{1, 3, 5\}$, the weight on the largest year $p_1^*$ declines from more than half of the experience down to $1 / 5$, while the weights on smaller years rise toward $1 / 5$.

\section{Kurtosis adjustments under \texorpdfstring{$f$}{f}-divergence ambiguity}\label{sec:divergence}

A third way to describe plausible alternative models around $P_0$ is to keep the same possible claim outcomes as the baseline model and reweight their probabilities. Following \citet{ali1966} and \citet{csiszar1967}, an $f$-divergence measures how far the likelihood ratio $\dd Q / \dd P_0$ deviates from one \citep{bental2013,duchi2021}. For a convex function $f : [0, \infty) \to \R \cup \{+\infty\}$ with $f(1) = 0$ and radius $r \ge 0$, we define
\begin{equation}\label{eq:f-div-ball}
\cQ_f(r) = \left\{ Q \ll P_0 \;\middle|\; \E_{P_0}\left[f\left(\frac{\dd Q}{\dd P_0}\right)\right] \le r \right\},
\end{equation}
where $Q \ll P_0$ means that $Q$ has a nonnegative density $\dd Q / \dd P_0$ with respect to $P_0$. Throughout this section, we solve the minimax problem \eqref{eq:dro-problem} over $\cQ_f(r)$. We consider two standard choices of $f$: Kullback--Leibler divergence $f(u) = u \log u - u + 1$ and $\chi^2$ divergence $f(u) = (u - 1)^2$. Because $\cQ_f(r)$ reweights the joint distribution of $(\Theta, X_1, \dots, X_T)$, alternative distributions in $\cQ_f(r)$ can simultaneously assign higher probability to extreme values of $\mu(\Theta)$ and to extreme values of $\varepsilon_t$.

We first show that classical exposure proportions remain minimax optimal across exponential dispersion families, the most important parametric models in actuarial modelling \citep{jewell1974,buhlmann2005,klugman2019}. For example, conditional on $\Theta$, the claims may follow a Poisson, negative binomial, gamma, inverse Gaussian, or Tweedie distribution, with any prior distribution on $\Theta$.

\begin{theorem}\label{thm:edf-invariance}
Suppose that under $P_0$, conditional on $\Theta$, the claim ratios $X_1, \dots, X_T$ are independent and follow an exponential dispersion family with exposures $v_1, \dots, v_T$. For any linear estimator $\widehat{\mu}$ in \eqref{eq:estimator} with total weight $Z$, the estimator with classical exposure weights $\widehat{\mu}_v = \mu_0 + c + Z(\bar{X}_v - \mu_0)$ satisfies
\begin{equation}\label{eq:edf-dom}
\sup_{Q \in \cQ_f(r)} \E_Q\left[(\widehat{\mu}_v - \mu(\Theta))^2\right] \le \sup_{Q \in \cQ_f(r)} \E_Q\left[(\widehat{\mu} - \mu(\Theta))^2\right]
\end{equation}
for every $f$-divergence ball $\cQ_f(r)$ with $r \ge 0$.
\end{theorem}

\begin{proof}
Set $Y_t = v_t X_t$ and $S = \sum_{t=1}^T Y_t = v_\bullet \bar{X}_v$. Recall that for an exponential dispersion family, each $Y_t$ has conditional cumulant generating function $\log \E_{P_0}[e^{s Y_t} \mid \Theta] = v_t \psi_\Theta(s)$, where $\psi_\Theta$ is the cumulant generating function for one unit of exposure given $\Theta$. By conditional independence of $Y_1, \dots, Y_T$ given $\Theta$, $S$ has conditional cumulant generating function $v_\bullet \psi_\Theta(s)$, and
\begin{equation*}
\E_{P_0}\left[Y_t e^{s S} \mid \Theta\right] = v_t \psi_\Theta'(s) e^{v_\bullet \psi_\Theta(s)} = \frac{v_t}{v_\bullet} \E_{P_0}\left[S e^{s S} \mid \Theta\right].
\end{equation*}
By uniqueness of the Laplace transform, $\E_{P_0}[Y_t \mid \Theta, S] = (v_t / v_\bullet) S$, so $\E_{P_0}[X_t \mid \Theta, \bar{X}_v] = \bar{X}_v$ almost surely for all $t$. Taking conditional expectations therefore gives $\E_{P_0}[\widehat{\mu} - \mu(\Theta) \mid \Theta, \bar{X}_v] = \widehat{\mu}_v - \mu(\Theta)$.

Write $L_1 = (\widehat{\mu}_v - \mu(\Theta))^2$ and $L_2 = (\widehat{\mu} - \mu(\Theta))^2$. Conditional Jensen's inequality yields $L_1 \le \E_{P_0}[L_2 \mid \Theta, \bar{X}_v]$. For any $Q \in \cQ_f(r)$ with density $h = \dd Q / \dd P_0$, set $\tilde{h} = \E_{P_0}[h \mid \Theta, \bar{X}_v]$. By Jensen's inequality for the convex function $f$, $\E_{P_0}[f(\tilde{h})] \le \E_{P_0}[f(h)] \le r$, so the measure $\tilde{Q}$ with density $\tilde{h}$ lies in $\cQ_f(r)$. Because $L_1$ is $(\Theta, \bar{X}_v)$-measurable,
\begin{equation*}
\E_Q[L_1] = \E_{P_0}[\tilde{h} L_1] \le \E_{P_0}\left[\tilde{h}\,\E_{P_0}[L_2 \mid \Theta, \bar{X}_v]\right] = \E_{\tilde{Q}}[L_2].
\end{equation*}
Taking the supremum over $Q \in \cQ_f(r)$ establishes \eqref{eq:edf-dom}.
\end{proof}

Theorem~\ref{thm:edf-invariance} shows that, under $f$-divergence ambiguity, actuaries working in standard exponential dispersion families should not alter classical exposure proportions. The proportions $p_t^* = v_t / v_\bullet$ remain minimax optimal for arbitrary unequal exposures under every $f$-divergence ball, so all robust adjustment belongs in the intercept $c$ and total credibility $Z$ applied to $\bar{X}_v$.

Not every $f$-divergence produces a finite worst-case squared error for claim distributions. In distributionally robust optimization, Kullback--Leibler divergence $f(u) = u \log u - u + 1$ with ball $\cQ_{\mathrm{KL}}(r)$ is a standard choice because convex duality links it to the moment generating function of the loss \citep{ahmadi2012,glasserman2014,lam2016,kuhn2025}. Under squared error, however, this requires the squared prediction error $U^2 = (\widehat{\mu} - \mu(\Theta))^2$ to have a finite exponential moment.

\begin{theorem}\label{thm:kl-breakdown}
Fix a linear estimator \eqref{eq:estimator} with error $U = \widehat{\mu} - \mu(\Theta)$. If $\E_{P_0}[\exp(s U^2)] = +\infty$ for every $s > 0$, then for every $r > 0$,
\begin{equation}\label{eq:kl-inf}
\sup_{Q \in \cQ_{\mathrm{KL}}(r)} \E_Q\left[(\widehat{\mu} - \mu(\Theta))^2\right] = +\infty.
\end{equation}
\end{theorem}

\begin{proof}
By standard Kullback--Leibler duality \citep{ahmadi2012,glasserman2014,shapiro2017,kuhn2025}, the worst-case expectation of any nonnegative random variable $L$ over $\cQ_{\mathrm{KL}}(r)$ satisfies
\begin{equation*}
\sup_{Q \in \cQ_{\mathrm{KL}}(r)} \E_Q[L] = \inf_{\eta > 0} \left\{ \eta \log \E_{P_0}\left[\exp(L / \eta)\right] + \eta r \right\}.
\end{equation*}
Setting $L = U^2$ immediately yields \eqref{eq:kl-inf}.
\end{proof}

Theorem~\ref{thm:kl-breakdown} shows that Kullback--Leibler divergence is unsuitable for credibility under squared error. Whenever $w \neq 0$, this breakdown occurs for all standard insurance claim distributions, including Poisson, negative binomial, exponential, gamma, inverse Gaussian, Tweedie (with power parameter at least $1$), lognormal, and Pareto models. Even the lightest of these upper tails decays no faster than $\exp(-a x \log x)$ for some $a > 0$, which is slower than any Gaussian tail $\exp(-s x^2)$. The prediction error $U$ is therefore not sub-Gaussian, so $\E_{P_0}[\exp(s U^2)] = +\infty$ for all $s > 0$ and the worst-case squared error is infinite for every $r > 0$. To obtain finite worst-case risk under $f$-divergence for insurance claims, actuaries must match the divergence penalty to the tail heaviness of the loss model. Polynomial divergences such as $\chi^2$ divergence remain finite whenever fourth moments exist, covering Poisson, negative binomial, exponential, gamma, inverse Gaussian, and Tweedie models. For heavier tails with infinite fourth moments, bounding the likelihood ratio directly keeps the worst-case risk finite whenever second moments exist \citep{shapiro2017}.

We therefore focus on $\chi^2$ divergence $f(u) = (u - 1)^2$ and its ball
\begin{equation}\label{eq:chi2-ball}
\cQ_{\chi^2}(r) = \left\{ Q \ll P_0 \;\middle|\; \E_{P_0}\left[\left(\frac{\dd Q}{\dd P_0} - 1\right)^2\right] \le r \right\}.
\end{equation}
We now solve the minimax problem \eqref{eq:dro-problem} over $\cQ_{\chi^2}(r)$. Under a fixed baseline model $P_0$, the expected squared error $\E_{P_0}[U^2]$ depends only on first and second moments. Under $\chi^2$ divergence, however, the worst-case expectation of a loss $L$ satisfies \citep[see][Theorem~1, for empirical baseline distributions]{duchi2019}
\begin{equation*}
\sup_{Q \in \cQ_{\chi^2}(r)} \E_Q[L] \le \E_{P_0}[L] + \sqrt{r \Var_{P_0}(L)},
\end{equation*}
with equality when $r$ is sufficiently small. Because the loss here is itself the squared prediction error $L = U^2$, its variance
\begin{equation*}
\Var_{P_0}(U^2) = \E_{P_0}[U^4] - \left(\E_{P_0}[U^2]\right)^2
\end{equation*}
depends on the fourth moment of $U$, and hence on the excess kurtoses of $\mu(\Theta)$ and $\varepsilon_1, \dots, \varepsilon_T$. Recall that the excess kurtosis of a random variable $Y$ is $\kappa_4(Y) / \Var(Y)^2$, where $\kappa_4(Y)$ is its fourth cumulant. To obtain a closed-form expression in terms of fourth moments, we restrict Theorem~\ref{thm:chi2-weights} to an additive model where $\mu(\Theta)$ and $\varepsilon_1, \dots, \varepsilon_T$ are mutually independent, so the distribution of the process errors does not vary with $\Theta$. Under this assumption, the minimax problem reduces to a scalar minimization over $Z$ that depends on these excess kurtoses. In Corollary~\ref{cor:chi2-kurtosis}, we will use this objective to determine whether $\chi^2$ ambiguity raises or lowers credibility relative to $Z^{\mathrm{BS}}$.

\begin{theorem}\label{thm:chi2-weights}
Fix $r \in (0, 2]$, and suppose that under $P_0$, the variables $\mu(\Theta), \varepsilon_1, \dots, \varepsilon_T$ are mutually independent with finite fourth moments, excess kurtosis $\gamma_\mu \ge 0$ for $\mu(\Theta)$, and excess kurtosis $\gamma_\varepsilon / v_t$ for each $\varepsilon_t$ ($\gamma_\varepsilon \ge 0$). Then among unbiased linear estimators with $c = 0$, the classical period weights $p_t^* = v_t / v_\bullet$ are uniquely optimal over $\cQ_{\chi^2}(r)$, and the worst-case expected squared error equals
\begin{equation}\label{eq:chi2-obj}
G_r(Z) = R_0(Z) + \sqrt{r V_4(Z)}, \qquad V_4(Z) = 2 R_0(Z)^2 + (1 - Z)^4 \gamma_\mu \tau^4 + \frac{Z^4}{v_\bullet^3} \gamma_\varepsilon \sigma^4.
\end{equation}
If $\mu(\Theta) - \mu_0$ and $\varepsilon_1, \dots, \varepsilon_T$ are also symmetric, then $c^* = 0$ is uniquely optimal among all linear estimators \eqref{eq:estimator}.
\end{theorem}

\begin{proof}
When $\mu(\Theta) - \mu_0$ and $\varepsilon_1, \dots, \varepsilon_T$ are symmetric, the pair $(\mu(\Theta), X)$ with $X = (X_1, \dots, X_T)^\top$ has the same law under $P_0$ as $(2\mu_0 - \mu(\Theta), 2\mu_0\ones - X)$. For any $Q \in \cQ_{\chi^2}(r)$, let $h(m, x) = \E_{P_0}[\dd Q / \dd P_0 \mid \mu(\Theta) = m,\, X = x]$ denote the projected density on $(\mu(\Theta), X)$ and define the symmetrized density
\begin{equation*}
\bar{g}(m, x) = \frac{1}{2}\left(h(m, x) + h(2\mu_0 - m, 2\mu_0\ones - x)\right).
\end{equation*}
By Jensen's inequality and convexity of $u \mapsto (u - 1)^2$, the measure $\bar{Q}$ with density $\bar{g}(\mu(\Theta), X)$ with respect to $P_0$ lies in $\cQ_{\chi^2}(r)$. Writing $\tilde{U} = \widehat{\mu} - c - \mu(\Theta)$, symmetry implies $\E_{\bar{Q}}[\tilde{U}] = 0$ and $\E_{\bar{Q}}[\tilde{U}^2] = \E_Q[\tilde{U}^2]$, so $\E_{\bar{Q}}[(\widehat{\mu} - \mu(\Theta))^2] = c^2 + \E_Q[\tilde{U}^2]$. Taking the supremum over $Q \in \cQ_{\chi^2}(r)$ shows that any $c \neq 0$ strictly increases the worst-case risk, so we may set $c = 0$ in both cases.

Write $U = (Z - 1)(\mu(\Theta) - \mu_0) + \sum_{t=1}^T w_t \varepsilon_t$ and $L = U^2$, so $\E_{P_0}[L] = R_0(0, w)$. For any $Q \in \cQ_{\chi^2}(r)$ with density $g = \dd Q / \dd P_0$, we have $\E_{P_0}[g] = 1$ and $\Var_{P_0}(g) \le r$. By the Cauchy--Schwarz inequality, we recover the standard $\chi^2$ divergence variance bound \citep{duchi2019},
\begin{equation}\label{eq:chi2-cs}
\E_Q[L] = \E_{P_0}[L] + \Cov_{P_0}(g, L) \le R_0(0, w) + \sqrt{r \Var_{P_0}(L)}.
\end{equation}
Because $A_0 = (Z - 1)(\mu(\Theta) - \mu_0)$ and $A_t = w_t \varepsilon_t$ ($t = 1, \dots, T$) are independent and centred with variances $s_0^2 = (1 - Z)^2 \tau^2$ and $s_t^2 = w_t^2 \sigma^2 / v_t$, all odd-power product terms vanish when expanding $\E_{P_0}[(\sum_{j=0}^T A_j)^4]$. Using $\sum_{j=0}^T s_j^2 = R_0(0, w)$, $\kappa_4(A_0) = (1 - Z)^4 \gamma_\mu \tau^4$, and $\kappa_4(A_t) = (w_t^4 / v_t^3) \gamma_\varepsilon \sigma^4$, we obtain
\begin{align*}
\Var_{P_0}(L) &= \E_{P_0}\left[\left(\sum_{j=0}^T A_j\right)^4\right] - R_0(0, w)^2 \\
&= \sum_{j=0}^T \left(\kappa_4(A_j) + 3 s_j^4\right) + 3 \sum_{j \neq k} s_j^2 s_k^2 - R_0(0, w)^2 \\
&= 3 \left(\sum_{j=0}^T s_j^2\right)^2 + \sum_{j=0}^T \kappa_4(A_j) - R_0(0, w)^2 \\
&= 2 R_0(0, w)^2 + (1 - Z)^4 \gamma_\mu \tau^4 + \sum_{t=1}^T \frac{w_t^4}{v_t^3} \gamma_\varepsilon \sigma^4.
\end{align*}

Since $\gamma_\mu, \gamma_\varepsilon \ge 0$ and $r \le 2$, we have $\Var_{P_0}(L) \ge 2 R_0(0, w)^2 \ge r R_0(0, w)^2$. Therefore the candidate density
\begin{equation*}
g^* = 1 + \sqrt{r}\,\frac{L - R_0(0, w)}{\sqrt{\Var_{P_0}(L)}}
\end{equation*}
satisfies $g^* \ge 1 - \sqrt{r} R_0(0, w) / \sqrt{\Var_{P_0}(L)} \ge 0$ everywhere, $\E_{P_0}[g^*] = 1$, and $\Var_{P_0}(g^*) = r$, attaining equality in \eqref{eq:chi2-cs}.

Finally, fix $Z = w_1 + \dots + w_T$. By the Cauchy--Schwarz inequality, $\sum_{t=1}^T w_t^2 / v_t \ge Z^2 / v_\bullet$ with unique equality at $w_t = Z v_t / v_\bullet$. Applying the Cauchy--Schwarz inequality twice gives
\begin{equation*}
Z^2 = \left(\sum_{t=1}^T \frac{w_t}{\sqrt{v_t}} \sqrt{v_t}\right)^2 \le \left(\sum_{t=1}^T \frac{w_t^2}{v_t}\right) v_\bullet = \left(\sum_{t=1}^T \frac{w_t^2}{v_t^{3/2}} \sqrt{v_t}\right) v_\bullet \le \left(\sum_{t=1}^T \frac{w_t^4}{v_t^3}\right)^{1/2} v_\bullet^{3/2},
\end{equation*}
so $\sum_{t=1}^T w_t^4 / v_t^3 \ge Z^4 / v_\bullet^3$ with unique equality at the same weights $w_t = Z v_t / v_\bullet$. Because both $R_0(0, w)$ and $\Var_{P_0}(L)$ increase in these two sums, $p_t^* = v_t / v_\bullet$ is uniquely optimal and the exact worst-case risk reduces to $G_r(Z)$ in \eqref{eq:chi2-obj}.
\end{proof}

\begin{corollary}\label{cor:chi2-kurtosis}
Under Theorem~\ref{thm:chi2-weights}, the unique minimizer $Z^*(r) \in (0, 1)$ of \eqref{eq:chi2-obj} satisfies, for every $r \in (0, 2]$ and all positive exposures $v_1, \dots, v_T$,
\begin{equation}\label{eq:kurtosis-threshold}
\begin{cases}
Z^*(r) > Z^{\mathrm{BS}}, & \text{if } \kappa \gamma_\mu > \gamma_\varepsilon, \\
Z^*(r) = Z^{\mathrm{BS}}, & \text{if } \kappa \gamma_\mu = \gamma_\varepsilon, \\
Z^*(r) < Z^{\mathrm{BS}}, & \text{if } \kappa \gamma_\mu < \gamma_\varepsilon.
\end{cases}
\end{equation}
\end{corollary}

\begin{proof}
Write $V_4(Z) = a_1(Z)^2 + a_2(Z)^2 + a_3(Z)^2$, where $a_1(Z) = \sqrt{2}\, R_0(Z)$, $a_2(Z) = \sqrt{\gamma_\mu}\,\tau^2(1 - Z)^2$, and $a_3(Z) = \sqrt{\gamma_\varepsilon / v_\bullet^3}\,\sigma^2 Z^2$. We differentiate $\sqrt{V_4(Z)}$ twice to get
\begin{equation*}
\frac{\dd^2}{\dd Z^2}\sqrt{V_4(Z)} = \frac{\left(\sum_{j=1}^3 a_j'(Z)^2\right)\left(\sum_{j=1}^3 a_j(Z)^2\right) - \left(\sum_{j=1}^3 a_j(Z) a_j'(Z)\right)^2}{V_4(Z)^{3/2}} + \frac{\sum_{j=1}^3 a_j(Z) a_j''(Z)}{\sqrt{V_4(Z)}}.
\end{equation*}
The first fraction is nonnegative by the Cauchy--Schwarz inequality, and the second is nonnegative because each $a_j(Z) \ge 0$ and $a_j''(Z) \ge 0$. Since $R_0''(Z) = 2(\tau^2 + \sigma^2 / v_\bullet) > 0$, we obtain $G_r''(Z) > 0$ for every $Z \in \R$, so $G_r'(Z)$ is strictly increasing on $\R$. At the endpoints, $G_r'(0) < 0$ and $G_r'(1) > 0$, so $G_r$ has a unique minimizer $Z^*(r) \in (0, 1)$ solving $G_r'(Z^*(r)) = 0$. At $Z = Z^{\mathrm{BS}}$, we have $R_0'(Z^{\mathrm{BS}}) = 0$, $1 - Z^{\mathrm{BS}} = (\sigma^2 / v_\bullet) / (\tau^2 + \sigma^2 / v_\bullet)$, and $Z^{\mathrm{BS}} = \tau^2 / (\tau^2 + \sigma^2 / v_\bullet)$, so
\begin{align*}
G_r'(Z^{\mathrm{BS}}) &= \frac{2\sqrt{r}}{\sqrt{V_4(Z^{\mathrm{BS}})}}\left(\frac{(Z^{\mathrm{BS}})^3}{v_\bullet^3}\gamma_\varepsilon\sigma^4 - (1 - Z^{\mathrm{BS}})^3 \gamma_\mu \tau^4\right) \\
&= \frac{2\sqrt{r}\,\tau^6\sigma^4\left(\gamma_\varepsilon - \kappa \gamma_\mu\right)}{v_\bullet^3(\tau^2 + \sigma^2 / v_\bullet)^3 \sqrt{V_4(Z^{\mathrm{BS}})}}.
\end{align*}
Because $G_r'$ is strictly increasing and vanishes at $Z^*(r)$, the sign of $Z^*(r) - Z^{\mathrm{BS}}$ is strictly opposite to the sign of $G_r'(Z^{\mathrm{BS}})$, which yields \eqref{eq:kurtosis-threshold}.
\end{proof}

Corollary~\ref{cor:chi2-kurtosis} shows that linear credibility depends on fourth moments once distributional ambiguity is present. Under a fixed baseline model, squared error loss depends only on first and second moments, so excess kurtosis plays no role. Under $\chi^2$ ambiguity, however, fourth moments determine whether credibility increases or decreases through the ratio $\kappa \gamma_\mu / \gamma_\varepsilon$, which does not depend on the total exposure $v_\bullet$ or the radius $r \in (0, 2]$. When between-risk heterogeneity has heavier tails relative to the credibility coefficient ($\kappa \gamma_\mu > \gamma_\varepsilon$), the worst-case likelihood ratio assigns extra weight to extreme high-risk or low-risk contracts, so the minimax estimator raises $Z^*(r)$ above $Z^{\mathrm{BS}}$. When within-risk variability has heavier tails ($\kappa \gamma_\mu < \gamma_\varepsilon$), extreme claim realizations dominate the worst-case squared error, so the minimax estimator lowers $Z^*(r)$ below $Z^{\mathrm{BS}}$. Only when $\kappa \gamma_\mu = \gamma_\varepsilon$ does classical credibility remain minimax optimal for heavy-tailed distributions.

\begin{figure}[ht]
\centering
\includegraphics{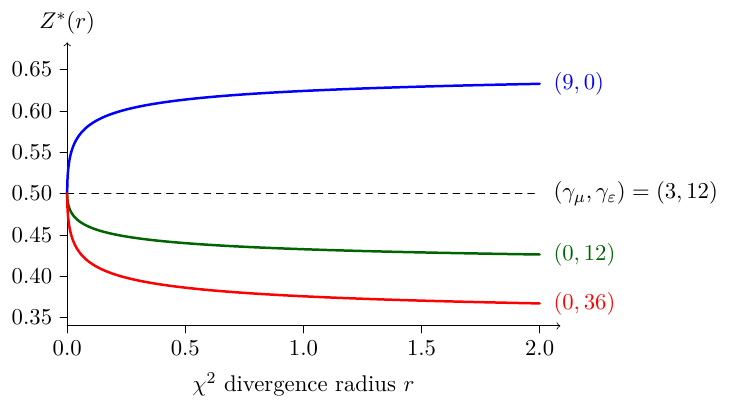}
\caption{Minimax credibility weight $Z^*(r)$ under $\chi^2$ divergence across excess kurtosis pairs $(\gamma_\mu, \gamma_\varepsilon)$ for $v = (1, 1, 1, 1)$, $\sigma^2 = 4.0$, and $\tau^2 = 1.0$ ($Z^{\mathrm{BS}} = 0.50$).}
\label{fig:chi2-kurtosis}
\end{figure}

We illustrate this excess kurtosis threshold from Corollary~\ref{cor:chi2-kurtosis} in Figure~\ref{fig:chi2-kurtosis} for four periods with equal exposure ($v = (1, 1, 1, 1)$, $\sigma^2 = 4.0$, $\tau^2 = 1.0$, $\kappa = 4.0$, $Z^{\mathrm{BS}} = 0.50$), contrasting balanced tails $(\gamma_\mu, \gamma_\varepsilon) = (3, 12)$ against heavy between-risk tails $(9, 0)$ and heavy claim tails $(0, 12)$ and $(0, 36)$.

\begin{remark}\label{rem:chi2-edf}
In heteroscedastic or skewed exponential dispersion families such as Poisson--gamma models, the classical period weights $p_t^* = v_t / v_\bullet$ remain optimal by Theorem~\ref{thm:edf-invariance}, so the $\chi^2$ minimax problem reduces to minimizing over $(c, Z)$. However, when the conditional variance and skewness of the claims depend on $\Theta$, the variance $\Var_{P_0}(U^2)$ also includes interactions between $\mu(\Theta)$ and those conditional claim moments. As a result, skewness induces a nonzero intercept $c^* \neq 0$, and the direction of $Z^*(r) - Z^{\mathrm{BS}}$ no longer depends solely on the marginal excess kurtoses $\gamma_\mu$ and $\gamma_\varepsilon$. Theorem~\ref{thm:chi2-weights} and Corollary~\ref{cor:chi2-kurtosis} isolate the fourth-moment mechanism in the additive homoscedastic setting.
\end{remark}

\section{Age discounting under nonstationary ambiguity}\label{sec:evolving}

So far, every ambiguity set we have examined is symmetric across historical periods: past observations $X_1, \dots, X_T$ share the same conditional expectation $\mu(\Theta)$ under $P_0$. In practice, however, claim distributions rarely remain constant over time. Social inflation, climate change, changes in claim handling or underwriting, and macroeconomic shifts can move the conditional claim distribution from one year to the next. Two common approaches each have limitations: ad hoc moving windows discard old years at a fixed cutoff without balancing drift against exposure volume, whereas parametric evolutionary credibility models \citep{gerber1975,sundt1981,ledolter1991,mahler1998,ahn2021,ahn2023} require specifying and estimating a stochastic process for the evolving risk parameter.

We argue that consecutive period-to-period Wasserstein bounds offer a simpler alternative inside the Bühlmann--Straub model, yielding an age-discounted credibility estimator whose experience window is determined by a drift bound $\delta$. Let us index historical periods chronologically by $t = 1, \dots, T$, so $t = 1$ is the oldest period, $t = T$ is the most recent period, and $t = T + 1$ is the target period to predict. In period $t \in \{1, \dots, T + 1\}$, let $F_t^\theta$ denote the conditional claim distribution for one unit of exposure given $\Theta = \theta$, with mean $\mu(\theta) - b_t$, where the drift $b_t$ does not depend on $\theta$ and $b_{T+1} = 0$. The observed claim ratio $X_t$ then satisfies
\begin{equation}\label{eq:drift-model}
X_t = \mu(\Theta) - b_t + \varepsilon_t, \qquad t = 1, \dots, T,
\end{equation}
where the joint distribution of $(\mu(\Theta), \varepsilon_1, \dots, \varepsilon_T)$ lies in the baseline moment set $\cQ_{\mathrm{BS}}$ in \eqref{eq:q-bs}. Let $\cW_2(F, G) = \inf_{\pi \in \Pi(F, G)} \left(\E_\pi[(Y - Y')^2]\right)^{1/2}$ denote the quadratic Wasserstein distance between two univariate distributions $F$ and $G$. For a drift bound $\delta > 0$, we define the nonstationary ambiguity set under \eqref{eq:drift-model} (with $b_{T+1} = 0$) as
\begin{equation}\label{eq:cond-w2}
\cQ_\delta = \left\{ Q \text{ satisfying \eqref{eq:drift-model}} \;\middle|\;
\begin{aligned}
&\text{the law of } (\mu(\Theta), \varepsilon_1, \dots, \varepsilon_T) \text{ lies in } \cQ_{\mathrm{BS}}, \\
&\cW_2\left(F_t^\theta, F_{t+1}^\theta\right) \le \delta \text{ for all } \theta \text{ and } t = 1, \dots, T
\end{aligned}
\right\}.
\end{equation}
In \eqref{eq:cond-w2}, the baseline moments $(\mu_0, \sigma^2, \tau^2)$ of $(\mu(\Theta), \varepsilon_1, \dots, \varepsilon_T)$ remain fixed, while the observations $X_t$ in \eqref{eq:drift-model} are allowed to drift away from $\mu(\Theta)$ by $-b_t$. The consecutive transport bound limits how much the conditional claim distribution can shift from one year to the next, and in particular restricts annual changes in the mean to $|b_t - b_{t+1}| \le \delta$. Notice that the expected squared error depends on $F_t^\theta$ only through its first two moments, so the transport constraint acts solely through the mean drift bound $|b_t - b_{t+1}| \le \delta$. Replacing $\cW_2$ in \eqref{eq:cond-w2} with any Wasserstein distance of order $q \ge 1$, or imposing $|b_t - b_{t+1}| \le \delta$ directly, therefore yields the same minimax estimator. In what follows, we write $x_+ = \max(x, 0)$ for the positive part of $x \in \R$.

\begin{theorem}\label{thm:evolving}
Over $\cQ_\delta$ in \eqref{eq:cond-w2}, the unique minimax linear estimator has $c^* = 0$ and weights $w_t^* = Z_\delta^* p_t^*$ with
\begin{equation}\label{eq:evolving-weights}
p_t^* = \frac{\tilde{v}_t}{\tilde{v}_\bullet}, \qquad Z_\delta^* = \frac{\tilde{v}_\bullet}{\tilde{v}_\bullet + \kappa}, \qquad \tilde{v}_t = v_t\left(1 - \frac{T + 1 - t}{h}\right)_+,
\end{equation}
where $\tilde{v}_\bullet = \sum_{t=1}^T \tilde{v}_t$, and the horizon $h > 1$ uniquely solves
\begin{equation}\label{eq:h-root}
\frac{\delta^2}{\sigma^2} \sum_{j=1}^T v_{T+1-j} \, j (h - j)_+ = 1.
\end{equation}
In particular, every period with $T + 1 - t \ge h$ (that is, $t \le T + 1 - h$) receives zero weight.
\end{theorem}

\begin{proof}
For any coupling $(Y, Y')$ of $F_t^\theta$ and $F_{t+1}^\theta$, the bound $|\E[Y] - \E[Y']| \le (\E[(Y - Y')^2])^{1/2}$ gives $|b_t - b_{t+1}| \le \delta$. Conversely, any path with $|b_t - b_{t+1}| \le \delta$ is realized in $\cQ_\delta$ by shifting a centred distribution of variance $\sigma^2$ by $-b_t$, since the quadratic Wasserstein distance between two shifted copies of the same distribution equals the distance between their means. Under any $Q \in \cQ_\delta$, we expand $\widehat{\mu} - \mu(\Theta) = c + (Z - 1)(\mu(\Theta) - \mu_0) + \sum_{t=1}^T w_t \varepsilon_t - \sum_{t=1}^T w_t b_t$ and obtain
\begin{equation*}
\E_Q\left[(\widehat{\mu} - \mu(\Theta))^2\right] = \tau^2(1 - Z)^2 + \sigma^2 \sum_{t=1}^T \frac{w_t^2}{v_t} + \left(c - \sum_{t=1}^T w_t b_t\right)^2.
\end{equation*}
Set $u_k = b_k - b_{k+1}$ for $k = 1, \dots, T$, so $|u_k| \le \delta$ and $b_t = \sum_{k=t}^T u_k$ (since $b_{T+1} = 0$). Writing $T_k(w) = \sum_{t=1}^k w_t$ for the cumulative weight up to period $k$, we interchange the order of summation to get
\begin{equation*}
\sum_{t=1}^T w_t b_t = \sum_{t=1}^T w_t \sum_{k=t}^T u_k = \sum_{k=1}^T u_k \sum_{t=1}^k w_t = \sum_{k=1}^T u_k T_k(w).
\end{equation*}
By the triangle inequality, for any $|u_1| \le \delta, \dots, |u_T| \le \delta$,
\begin{equation*}
\left|c - \sum_{k=1}^T u_k T_k(w)\right| \le |c| + \delta \sum_{k=1}^T |T_k(w)|,
\end{equation*}
with equality when each $u_k \in \{-\delta, \delta\}$ is chosen so that $-u_k T_k(w)$ has the same sign as $c$. Squaring both sides gives the worst-case squared bias $\left(|c| + \delta \sum_{k=1}^T |T_k(w)|\right)^2$, so $c^* = 0$ is uniquely optimal. If $Z = 0$, the worst-case risk is at least $\tau^2$, which strictly exceeds the risk $\sigma^2 / (\tilde{v}_\bullet + \kappa) < \tau^2$ achieved below. For $Z \neq 0$, we write $w = Z p$ with $\sum_{t=1}^T p_t = 1$ and minimize
\begin{equation*}
V_\delta(p) = \sigma^2 \sum_{t=1}^T \frac{p_t^2}{v_t} + \delta^2 S(p)^2, \qquad S(p) = \sum_{k=1}^T \left|T_k(p)\right|,
\end{equation*}
over all signed vectors $p \in \R^T$ satisfying $\sum_{t=1}^T p_t = 1$.

The left side of \eqref{eq:h-root} is continuous in $h$, equals $0$ at $h = 1$, and increases strictly to $+\infty$ as $h \to \infty$, so \eqref{eq:h-root} has a unique root $h > 1$. Set $B(h) = \sum_{t=1}^T v_t (h - (T + 1 - t))_+ = h \tilde{v}_\bullet > 0$, so $p_t^* = v_t (h - (T + 1 - t))_+ / B(h) \ge 0$ satisfies $\sum_{t=1}^T p_t^* = 1$ and $T_k(p^*) \ge 0$ for every $k$. Thus $S^* = S(p^*) = \sum_{t=1}^T (T + 1 - t) p_t^*$, and from \eqref{eq:h-root} we obtain $\delta^2 S^* = \sigma^2 / B(h)$. Let $m = \lfloor h \rfloor \ge 1$ denote the greatest integer not exceeding $h$, and define
\begin{equation*}
\xi_k = \begin{cases}
1, & k \ge T + 1 - m, \\
h - m, & k = T - m, \\
0, & k < T - m,
\end{cases}
\end{equation*}
for $k = 1, \dots, T$. Because $\xi_k \in [0, 1]$, we have $|T_k(p)| \ge \xi_k T_k(p)$ for every $p \in \R^T$, with equality at $p^*$ since $T_k(p^*) = 0$ for all $k \le T - m$ (and also at $k = T + 1 - m$ whenever $h = m$). Interchanging the order of summation gives
\begin{equation*}
S(p) - S^* \ge \sum_{k=1}^T \xi_k \left(T_k(p) - T_k(p^*)\right) = \sum_{t=1}^T \left(\sum_{k=t}^T \xi_k\right)(p_t - p_t^*) = \sum_{t=1}^T \min(T + 1 - t, h)(p_t - p_t^*).
\end{equation*}
For every $t = 1, \dots, T$, we can directly compute
\begin{align}\label{eq:evolving-constant}
\frac{\sigma^2}{v_t} p_t^* + \delta^2 S^* \min(T + 1 - t, h) &= \frac{\sigma^2 (h - (T + 1 - t))_+}{B(h)} + \frac{\sigma^2 \min(T + 1 - t, h)}{B(h)} \nonumber \\
&= \frac{\sigma^2 h}{B(h)} = \frac{\sigma^2}{\tilde{v}_\bullet},
\end{align}
which does not depend on $t$.

Using $a^2 - b^2 = (a - b)^2 + 2b(a - b)$ on each squared term of $V_\delta(p) - V_\delta(p^*)$, we obtain
\begin{align*}
V_\delta(p) - V_\delta(p^*) &= \sigma^2 \sum_{t=1}^T \frac{(p_t - p_t^*)^2}{v_t} + \delta^2 \left(S(p) - S^*\right)^2 \\
&\quad + 2 \sigma^2 \sum_{t=1}^T \frac{p_t^*}{v_t}(p_t - p_t^*) + 2 \delta^2 S^* \left(S(p) - S^*\right) \\
&\ge \sigma^2 \sum_{t=1}^T \frac{(p_t - p_t^*)^2}{v_t} + \delta^2 \left(S(p) - S^*\right)^2 \\
&\quad + 2 \sum_{t=1}^T \left(\frac{\sigma^2}{v_t} p_t^* + \delta^2 S^* \min(T + 1 - t, h)\right)(p_t - p_t^*) \\
&= \sigma^2 \sum_{t=1}^T \frac{(p_t - p_t^*)^2}{v_t} + \delta^2 \left(S(p) - S^*\right)^2 + \frac{2\sigma^2}{\tilde{v}_\bullet} \sum_{t=1}^T (p_t - p_t^*) \\
&= \sigma^2 \sum_{t=1}^T \frac{(p_t - p_t^*)^2}{v_t} + \delta^2 \left(S(p) - S^*\right)^2 \ge 0,
\end{align*}
where the inequality uses the lower bound on $S(p) - S^*$, the second equality uses \eqref{eq:evolving-constant}, and the last equality uses $\sum_{t=1}^T p_t = \sum_{t=1}^T p_t^* = 1$. Equality holds if and only if $p = p^*$. Multiplying \eqref{eq:evolving-constant} by $p_t^*$ and summing over $t$ gives $V_\delta(p^*) = \sigma^2 / \tilde{v}_\bullet$. Minimizing $\tau^2(1 - Z)^2 + (\sigma^2 / \tilde{v}_\bullet) Z^2$ over $Z \in \R$ then yields $Z_\delta^* = \tilde{v}_\bullet / (\tilde{v}_\bullet + \kappa)$.
\end{proof}

The main message of Theorem~\ref{thm:evolving} is that minimizing within-risk variance and guarding against temporal drift pull historical period weights in opposite directions. To reduce within-risk variance $\sigma^2 / v_t$, an actuary pools as many past years as possible. To guard against period-to-period shifts of size $\delta$, older years must be downweighted because drift accumulates over time. Under the nonstationary ambiguity set $\cQ_\delta$, the minimax estimator balances these two effects by discounting each period's exposure linearly with age through $(1 - (T + 1 - t) / h)_+$ and applying the classical Bühlmann--Straub credibility structure to the discounted volumes. Larger drift $\delta$ shortens the horizon $h$, discards all years with $T + 1 - t \ge h$, and reduces total credibility $Z_\delta^*$.

A similar linear age discount arises in \citet{keehan2025}, who weight past observations inside a $1$-Wasserstein ball around an empirical distribution by trading off effective sample size against linear drift. In the credibility setting of Theorem~\ref{thm:evolving}, the same linear decay $(1 - (T + 1 - t) / h)_+$ multiplies the unequal period exposures $v_t$, with the horizon $h$ solving \eqref{eq:h-root}, and directly determines both the period weights $p_t^*$ and the credibility weight $Z_\delta^*$. Because the optimal weights $w_t^*$ are nonnegative, the worst-case drift pushes every period in the same direction, reaching $|b_t| = \delta(T + 1 - t)$ at age $T + 1 - t$. The problem is therefore equivalent to minimax linear estimation under a bound on the bias of each period \citep{sacks1978,armstrong2018}, where weights decaying linearly with age also arise and remain close to minimax optimal even compared with nonlinear estimators \citep{donoho1991}.

Notice how Wasserstein ambiguity $\cQ_{\cW_2}(\varepsilon)$ with $\gamma_t = 1$ (Theorem~\ref{thm:w2-unweighted}) and nonstationary ambiguity (Theorem~\ref{thm:evolving}) change the role of exposure. In classical credibility, raw volume $v_t$ measures statistical precision ($\sigma^2 / v_t$). Under ambiguity, high precision does not guarantee relevance for future claims. Both results keep the classical form $p_t^* = \tilde{v}_t / \tilde{v}_\bullet$ and $Z^* = \tilde{v}_\bullet / (\tilde{v}_\bullet + \kappa)$, but replace raw volume $v_t$ by an \emph{effective exposure} $\tilde{v}_t$:
\begin{equation*}
\tilde{v}_t = \frac{v_t}{1 + (\lambda^* / \sigma^2) v_t} \quad\text{(exposure capping)}, \qquad \tilde{v}_t = v_t\left(1 - \frac{T + 1 - t}{h}\right)_+ \quad\text{(age discounting)}.
\end{equation*}
Under exposure capping, effective exposure is bounded above by $\sigma^2 / \lambda^*$, limiting the weight assigned to one large year. Under age discounting, historical relevance decays as potential drift accumulates. This decay produces a finite experience window.

\begin{figure}[ht]
\centering
\includegraphics{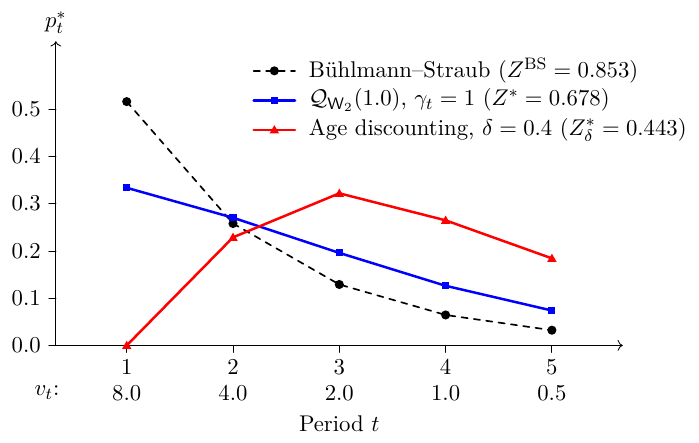}
\caption{Normalized period weights $p_t^*$ on $v = (8.0, 4.0, 2.0, 1.0, 0.5)$ with $\sigma^2 = 4.0$ and $\tau^2 = 1.5$ under classical credibility, $\cQ_{\cW_2}(\varepsilon)$ with $\gamma_t = 1$, and nonstationary ambiguity.}
\label{fig:weight-profiles}
\end{figure}

We plot in Figure~\ref{fig:weight-profiles} how exposure capping (Theorem~\ref{thm:w2-unweighted}) and age discounting under nonstationary ambiguity (Theorem~\ref{thm:evolving}) reshape the normalized period weights $p_t^*$ on a five-year contract with volumes $v = (8.0, 4.0, 2.0, 1.0, 0.5)$, $\sigma^2 = 4.0$, and $\tau^2 = 1.5$. Classical credibility places more than half of its weight on the oldest year ($t = 1$) because that year has the largest volume. Under $\cQ_{\cW_2}(\varepsilon)$ with $\gamma_t = 1$ ($\varepsilon = 1.0$), the weight on that dominant year drops and all smaller years receive higher weights. Age discounting ($\delta = 0.4$) yields an experience horizon $h = 4.55$, drops the oldest year $t = 1$ to zero despite its large exposure, and peaks at $t = 3$ where recent relevance and exposure volume balance.

\section{Numerical illustrations}\label{sec:numerics}

In this section, we compare the classical Bühlmann--Straub estimator against five distributionally robust estimators developed in the preceding sections on a common five-year contract. Our goal is to measure how each estimator performs not only under the ambiguity set it was designed for, but also under alternative forms of misspecification. We use the five-year contract from Figure~\ref{fig:weight-profiles} with exposures $v = (8.0, 4.0, 2.0, 1.0, 0.5)$, $\sigma^2 = 4.0$, and $\tau^2 = 1.5$, which gives $Z^{\mathrm{BS}} = 0.8532$. Because the $\chi^2$ divergence estimator and its worst-case risk also depend on fourth moments, we specify symmetric $t$ distributions with $5$ degrees of freedom for both $\mu(\Theta)$ and claims for one unit of exposure, yielding excess kurtoses $\gamma_\mu = \gamma_\varepsilon = 6$ and $\kappa \gamma_\mu > \gamma_\varepsilon$.

We compare the classical Bühlmann--Straub estimator, moment intervals ($\cQ_0$ with $\beta = 0.5$, $\overline{\sigma}^2 = 4.0$, $\overline{\tau}^2 = 1.5$), $\cQ_{\cW_2}(\varepsilon)$ with $\gamma_t = v_t$ ($\varepsilon = 1.5$), $\cQ_{\cW_2}(\varepsilon)$ with $\gamma_t = 1$ ($\varepsilon = 1.0$), $\chi^2$ divergence ($r = 1.0$), and age discounting ($\delta = 0.4$). Table~\ref{tab:cross-stress} reports their credibility weights and expected squared error across five criteria: baseline risk $R_0$, worst-case expected squared error under $\cQ_{\cW_2}(1.0)$ with $\gamma_t = 1$ ($R_{\cW_2}$), risk under a mean shift of $1.5$ in period~$1$ ($R_1$), worst-case expected squared error under $\cQ_\delta$ at $\delta = 0.4$ ($R_\delta$), and worst-case expected squared error under $\chi^2$ divergence at $r = 1.0$ ($R_{\chi^2}$).

\begin{table}[t]
\centering
\setlength{\tabcolsep}{4.5pt}
\caption{Weights and expected squared error for six credibility estimators on $v = (8.0, 4.0, 2.0, 1.0, 0.5)$ with $\sigma^2 = 4.0$, $\tau^2 = 1.5$, and $\gamma_\mu = \gamma_\varepsilon = 6$. Lowest risk per column is in bold.}
\label{tab:cross-stress}
\begin{tabular}{@{}lcccccccc@{}}
\toprule
Estimator & $Z$ & $p_1$ & $p_5$ & $R_0$ & $R_{\cW_2}$ & $R_1$ & $R_{\delta}$ & $R_{\chi^2}$ \\
\midrule
Bühlmann--Straub & 0.8532 & 0.516 & 0.032 & \textbf{0.2202} & 0.9555 & 0.6565 & 2.2371 & 0.5621 \\
Moment intervals ($\beta = 0.5$) & 0.8715 & 0.516 & 0.032 & 0.2208 & 0.9781 & 0.6760 & 2.3250 & 0.5614 \\
$\cQ_{\cW_2}(1.5)$, $\gamma_t = v_t$ & 0.7470 & 0.516 & 0.032 & 0.2400 & 0.8740 & 0.5745 & 1.7862 & 0.6625 \\
$\cQ_{\cW_2}(1.0)$, $\gamma_t = 1$ & 0.6783 & 0.334 & 0.074 & 0.2992 & \textbf{0.7782} & \textbf{0.4145} & 1.2873 & 0.8819 \\
$\chi^2$ divergence ($r = 1.0$) & 0.8652 & 0.516 & 0.032 & 0.2204 & 0.9700 & 0.6691 & 2.2942 & \textbf{0.5612} \\
Age discounting ($\delta = 0.4$) & 0.4425 & 0.000 & 0.184 & 0.6252 & 1.0331 & 0.6252 & \textbf{0.8362} & 2.0892 \\
\bottomrule
\end{tabular}
\end{table}

Let us highlight two practical insights from Table~\ref{tab:cross-stress}. First, when one large or old period is affected by a mean shift or temporal drift, reshaping exposure weights is far more effective than shrinking $Z$ uniformly. By capping the dominant oldest period ($p_1$ falls from $0.516$ to $0.334$), $\cQ_{\cW_2}(\varepsilon)$ with $\gamma_t = 1$ cuts $R_1$ by $37\%$ (from $0.6565$ to $0.4145$) while increasing baseline risk by $36\%$ ($0.2202$ to $0.2992$). Under temporal drift, age discounting assigns zero weight to period~$1$ and reduces $R_\delta$ by more than $60\%$ (from $2.2371$ to $0.8362$), though baseline risk $R_0$ rises because period~$1$ is discarded and the remaining volumes are discounted, reducing total effective exposure from $15.5$ to $2.12$.

Second, Table~\ref{tab:cross-stress} confirms that no robust credibility formula dominates across all ambiguity scenarios. Because between-risk uncertainty pushes $Z^*$ upward, both moment intervals ($\cQ_0$, $\beta = 0.5$) and $\chi^2$ divergence ($r = 1.0$) improve $R_{\chi^2}$ while increasing $R_1$. Conversely, age discounting protects strongly against temporal drift but performs poorly under $\chi^2$ divergence. Similarly, if the mean shift of $1.5$ occurs in the smallest, most recent period~$5$ rather than period~$1$, the expected squared errors are $0.2219$ for the classical Bühlmann--Straub estimator, $0.3048$ for $\cQ_{\cW_2}(1.0)$ with $\gamma_t = 1$, and $0.6402$ for age discounting. This ordering matches the baseline risk ranking. To select a distributionally robust credibility rule, an insurer must therefore diagnose which source of model uncertainty poses the primary pricing risk.

\begin{figure}[ht]
\centering
\includegraphics{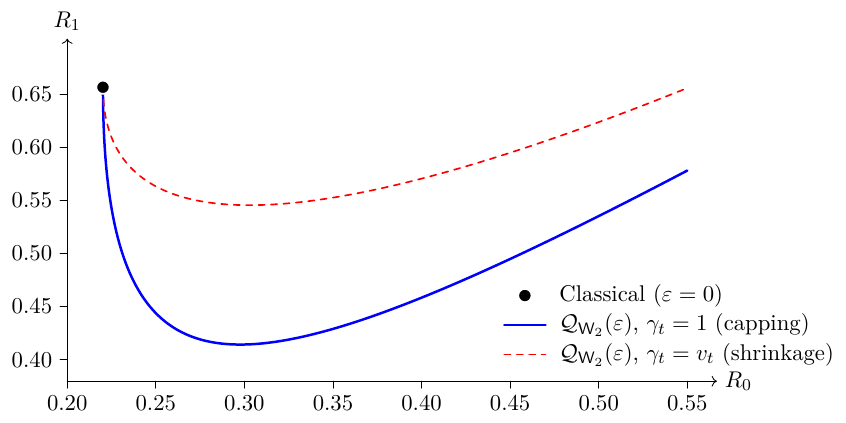}
\caption{Tradeoff between baseline risk $R_0$ and the risk $R_1$ under a mean shift in period~$1$ as the Wasserstein radius $\varepsilon$ varies on the five-year contract.}
\label{fig:frontier}
\end{figure}

In Figure~\ref{fig:frontier}, we plot baseline risk $R_0$ against the risk $R_1$ under a mean shift in period~$1$ as the quadratic Wasserstein radius increases. Because setting $\gamma_t = v_t$ reduces all weights proportionally without lowering the $51.6\%$ share placed on period~$1$, $R_1$ cannot fall below $0.5456$ before baseline risk rises steeply. Setting $\gamma_t = 1$ caps the dominant period and achieves substantially lower $R_1$ at every level of baseline risk.

\section{Conclusion}\label{sec:conclusion}

Classical credibility determines how much weight to place on past claims under a known probability model by balancing between-risk heterogeneity against within-risk variability. Once model ambiguity is present, treating robustness as a generic reduction in credibility is no longer justified. In our distributionally robust framework for the Bühlmann--Straub model, we show that actuaries must align the ambiguity structure with the specific source of misspecification in the pricing model.

Let us draw two practical conclusions from our results. First, the direction of the credibility adjustment depends on which source of model uncertainty is present. Ambiguity about the collective premium raises credibility, ambiguity about individual claims lowers it, and scaling both sources proportionally does not change the classical credibility weight. When the errors of both predictors can be dependent, combining them no longer reduces variance, so credibility moves toward zero or one. Second, under model ambiguity, raw exposure volume no longer coincides with historical relevance. Under $f$-divergence ambiguity, classical exposure proportions remain minimax optimal across exponential dispersion families, and in additive models fourth moments determine the direction of the credibility adjustment through $\chi^2$ divergence. Under $\cQ_{\cW_2}(\varepsilon)$ with $\gamma_t = 1$, the effective exposure of dominant years is capped by $\sigma^2 / \lambda^*$, whereas under nonstationary ambiguity, older exposures are discounted linearly to zero beyond a finite horizon.

A limitation common to distributionally robust optimization is that the ambiguity radii $\varepsilon$, $r$, and $\delta$ must still be chosen in practice, and calibrating them from historical data remains an open problem. Extending the analysis to nonlinear Bayesian premiums and to hierarchical multi-contract models that separate common portfolio shifts from individual relative risk also remains open for further study.

\section*{Acknowledgements}

Christopher Blier-Wong acknowledges financial support from the Natural Sciences and Engineering Research Council of Canada (RGPIN-2025-06879).

\section*{Declaration of generative AI use}

The initial idea and problem formulation were developed by the author. Generative artificial intelligence tools were used to assist with drafting, editing, validating proofs, and simplifying mathematical expressions. The author reviewed and verified all derivations and numerical results, and takes full responsibility for the content of the manuscript.

\bibliographystyle{apalike}
\bibliography{references}

\end{document}